\documentclass[%
 reprint,
 amsmath,amssymb,
 aps,
 prd,
]{revtex4-2}
\usepackage{url}
\usepackage{footnote}
\usepackage{enumitem}
\usepackage{graphicx}
\usepackage{dcolumn}
\usepackage{bm}
\usepackage{xcolor}
\usepackage{hyperref}
\usepackage{ulem}

\begin{document}

\preprint{APS/123-QED}


\title{Imprint of Light Massive Relic (LiMR) distribution functions on nonlinear Structure Formation}



\author{Vikhyat Sharma}
\email{vikhyat.sharma@students.iiserpune.ac.in}
\author{Arka Banerjee}
\affiliation{%
 Department of Physics, Indian Institute of Science Education and Research, Homi Bhabha Road, Pashan, Pune 411008, India
}%

\begin{abstract}
\section*{Abstract}
Light massive relics (LiMRs) encompass a broad class of cosmological species whose relic abundance and momentum distributions can leave imprints on the growth of cosmic structure. We investigate whether nonlinear gravitational evolution can distinguish LiMRs with different momentum distributions when their cosmological signatures are nearly degenerate in linear theory. We consider Fermi-Dirac (FD), Bose-Einstein (BE), and Dodelson-Widrow (DW) distributions and study their impact on matter clustering using cosmological N-body simulations. We find that the intrinsically different low-velocity tails of the FD and BE distributions lead to distinct virialization histories: BE particles have a larger population at low velocities, resulting in more efficient virialization at high redshift and enhanced matter clustering compared with the FD case. For a Dirac-fermion LiMR benchmark with mass $m_X=1.1 \ \mathrm{eV}$ and present-day temperature $T_X^{(0)} = 1.50 \ \mathrm{K}$, this difference produces a 2--3\% enhancement in the total matter power spectrum and a 12--14\% difference in the LiMR power spectrum around $k \sim 1 \ h\,\mathrm{Mpc}^{-1}$ at $z = 0$. However, for more realistic LiMR values, with $T_X^{(0)} = 0.91 \ \mathrm{K}$, the effects are much smaller, at the level of $\sim$ 0.3\% on the total matter power spectrum. Our results show that linear-level degeneracies in LiMR models can indeed be broken by nonlinear clustering, but will require extremely precise measurements in the allowed region of parameter space.

\begin{description}
\item[Keywords]
N-body simulations, Large Scale structures, LiMRs, Structure formation

\end{description}
\end{abstract}

\maketitle


\section{Introduction}
Extensions of the $\Lambda$CDM model that contain additional light relics provide a well-motivated framework for exploring physics beyond the Standard Model\,\cite{PhysRevD.87.083008, PhysRevD.83.113011, Baumann:2015rya, PhysRevD.80.015003, PhysRevD.84.123511, PhysRevD.85.063510, Archidiacono:2013fha, PhysRevD.86.043509}. Light Massive Relics (LiMRs) are particularly interesting in this context because, if they decouple from the primordial plasma while relativistic, they contribute to the radiation energy density at early times and can subsequently become non-relativistic, contributing to the matter density at late times\,\cite{DePorzio:2020wcz, 2013JCAP...03..019V, Xu:2021rwg, Dvorkin:2022jyg, Silva:2026ine, 10.48550/arxiv.2203.07064}. Their relativistic energy density is commonly parameterized by an excess in the effective number of relativistic species, $\Delta N_{\rm eff}$. At the same time, their large thermal velocities lead to free-streaming and a suppression of matter clustering on scales below the corresponding free-streaming scale. Thus, LiMRs leave potentially observable signatures both in the early Universe, through their contribution to $\Delta N_{\rm eff}$, and in the late-time large-scale structure through their impact on the growth of matter perturbations\,\cite{https://doi.org/10.1155/2012/608515, Banerjee_2018, Baumann_2016}.

A variety of beyond the Standard Model (BSM) scenarios can give rise to LiMRs, including axions\,\cite{article, 10.1093/mnras/stac126, PhysRevD.90.043507}, sterile neutrinos\,\cite{ABAZAJIAN20171, PhysRevD.87.083515, PhysRevD.79.045026, Boyarsky:2018tvu}, and other light states in hidden sectors\,\cite{PhysRevD.92.055033, Baumann:2017gkg, PhysRevLett.129.021302}. Depending on their production mechanism, these particles can possess either thermal or nonthermal phase-space distributions\cite{PhysRevLett.72.17, PhysRevLett.82.2832, PhysRevD.64.023501, PhysRevD.105.103503, DePorzio:2026zba}. Thermal relics can, for example, follow Fermi--Dirac (FD) or Bose--Einstein (BE) distributions, whereas nonthermal production mechanisms can yield distributions that differ from these equilibrium forms. An important example is the Dodelson--Widrow (DW)\,\cite{PhysRevLett.72.17} mechanism for sterile-neutrino production, which gives a distribution approximately proportional to the active-neutrino FD distribution with a suppressed normalization. The contribution of a relativistic relic to $\Delta N_{\rm eff}$ depends on its spin, temperature, and phase-space distribution\,\cite{wallisch_2018, CMB-S4:2016ple, Banerjee:2025gwe}. 

For relics decoupling sufficiently late to attain the minimum temperature allowed by entropy conservation, the contributions of a real scalar, a Weyl fermion, and a massless vector boson are approximately $\Delta N_{\rm eff}=0.027$, $0.047$, and $0.054$ respectively\,\cite{2020, Baumann:2018muz, Caloni_2024, Brust:2013ova}. These additional light species can also leave characteristic signatures in the late-time large-scale structure through their free-streaming behavior. Consequently, cosmological observables such as the total matter power spectrum, halo abundance, halo density profiles, and weak-lensing signals provide complementary probes of the underlying properties of LiMRs\,\cite{Celik:2025wkt, 10.1111/j.1365-2966.2011.20222.x, Castorina:2013wga, Brandbyge:2008rv}. The effects of LiMRs on linear cosmological observables have been extensively studied\,\cite{Verdiani:2025jcf, Baumann_2018}. At the same time, recent work has begun to investigate their signatures in the nonlinear regime using cosmological N-body simulations\,\cite{Banerjee:2022era, upadhye2024hotonceneutrinoshot, pierobon2024tricktreatallsupereasy, Banerjee:2016zaa, Chen_2023, Brandbyge_2017}.

In our previous work,\cite{zmw5-935r}, we developed a framework for fully nonlinear cosmological N-body simulations containing three particle species: cold dark matter (CDM), Standard Model(SM) neutrinos, and LiMRs. We investigated the impact of LiMRs on a range of cosmological observables, including the total matter power spectrum, halo mass function, mass--concentration relation, three-dimensional halo density profiles, and weak-lensing signals around massive clusters. The framework accommodates both thermal and nonthermal LiMR distributions and therefore provides a natural starting point for investigating whether differences in the underlying phase-space distributions can influence nonlinear structure formation. In particular, different LiMR cosmologies can be constructed to yield nearly identical $\Delta N_{\rm eff}$ and linear total matter power spectra despite differing distribution functions. Consequently, the linear predictions from Boltzmann codes such as \texttt{CLASS}\,\cite{2011arXiv1104.2932L, 2011JCAP...09..032L, Munoz:2018ajr} are nearly degenerate for these models. In this work, we investigate whether this degeneracy persists in the nonlinear regime by comparing three LiMR cosmologies, in which the LiMRs follow thermal FD, thermal BE, or nonthermal DW distributions. We construct models with closely matched $\Delta N_{\rm eff}$ and linear observables and use our nonlinear N-body framework to quantify the resulting differences in structure formation. We then examine the physical origin of these differences and determine whether nonlinear observables can retain information about the underlying LiMR distribution function that is inaccessible to linear probes.

This paper is organized as follows. Section \ref{sec:2} describes the formalism adopted to construct LiMR cosmologies with closely matched values of $\Delta N_{\rm eff}$ and linear matter power spectra. We investigate different choices of LiMR mass and temperature and demonstrate that the linear matter power spectra are most closely matched when the LiMR free-streaming scales and $\Omega_{\rm LiMR}$ are held fixed. We then describe the setup of the three cosmological N-body simulations considered in this work, which comprise a CDM component and a LiMR component with FD, BE, or DW distribution functions. Section \ref{sec:3} presents the results of our N-body simulations. We begin by examining the two-dimensional density-field maps for the different LiMR distribution functions. We then compare the linear matter power spectra computed with \texttt{CLASS} to the nonlinear power spectra measured in the simulations, focusing on differences across the various distribution functions. This is followed by an analysis of the three-dimensional density profiles of dark matter halos and the corresponding LiMR density profiles. Section \ref{sec:4} investigates the redshift evolution of LiMR particle velocities and their virialization histories, relating these results to the redshift dependence of the differences in the nonlinear matter power spectra of the FD and BE cosmologies. In Section \ref{sec:5}, we extend our analysis to LiMR parameters in the observationally allowed region at the 95\% C.L. and examine how the differences in nonlinear clustering are affected by these parameter choices. Finally, Section \ref{sec:6} summarizes our main results and discusses their implications.

\section{Methodology}
\label{sec:2}

\subsection{Formalism}
\label{sec:Formalism}

We consider LiMRs with three different phase-space distribution functions: a thermal FD distribution, a thermal BE distribution, and a nonthermal DW distribution. The corresponding momentum-space distribution functions (considering zero chemical potential) are given by
\begin{equation}
f^{\rm FD}(p)=\frac{1}{\exp\left(p/T_i\right)+1} \quad ,
\end{equation}
\begin{equation}
f^{\rm BE}(p)=\frac{1}{\exp\left(p/T_i\right)-1} \quad , \text{and}
\end{equation}
\begin{equation}
f^{\rm DW}(p)=\frac{\chi}{\exp\left(p/T_i\right)+1} \quad ,
\end{equation}
where $p$ denotes the physical momentum and $T_i(z)=T_{i,0}(1+z)$ is the temperature associated with the LiMR distribution. For the DW distribution, $\chi$ is a dimensionless normalization factor that sets the LiMR abundance relative to a FD distribution. In this work, we choose the normalization $\chi = \Delta N_{\rm eff}^{FD}$ to closely match the value of $\Delta N_{\rm eff}$ for the DW and FD models.

We perform fully nonlinear cosmological N-body simulations using the pipeline developed in our previous work,\cite{zmw5-935r}. We begin by using the \texttt{Py-RePS}\,\cite{git_code} framework, which internally calls the \texttt{CLASS} Boltzmann code to calculate the linear matter power spectrum, transfer functions, and growth rates required to generate the initial conditions at the starting redshift, $z_{\rm init}=99$. These quantities are subsequently passed to \texttt{N-GenIC}, which generates the initial particle positions and velocities using the Zel'dovich approximation\,\cite{1970AA.....5...84Z} for use as the initial conditions of the \texttt{Gadget-3}\,\cite{10.1111/j.1365-2966.2005.09655.x} N-body simulations. For the LiMR models considered in this work, we calculate the present-day matter density parameter, $\Omega_{\rm LiMR}$, and the corresponding free-streaming wavenumber, $k_{\rm fs}$, using the expressions given below. 
\begin{equation}
\Omega_{i,0}^{\rm FD} = \left( \frac{m_\nu}{93.14 h^2} \right) \cdot \left( \frac{m_i}{m_\nu} \right) \cdot \left( \frac{g_i}{g_\nu} \right) \cdot \left( \frac{T_{i,0}}{T_{\nu,0}} \right)^3 \quad ,
\label{eq:omega_fd}
\end{equation}

\begin{equation}
\Omega_{i,0}^{\rm BE} = \frac{4}{3}\times\left( \frac{m_\nu}{93.14 h^2} \right) \cdot \left( \frac{m_i}{m_\nu} \right) \cdot \left( \frac{g_i}{g_\nu} \right) \cdot \left( \frac{T_{i,0}}{T_{\nu,0}} \right)^3 \ ,
\label{eq:omega_be}
\end{equation}

\begin{equation}
\Omega_{i,0}^{\rm DW} = \chi \left( \frac{m_\nu}{93.14 h^2} \right) \cdot \left( \frac{m_i}{m_\nu} \right) \cdot \left( \frac{g_i}{g_\nu} \right) \cdot \left( \frac{T_{i,0}}{T_{\nu,0}} \right)^3 \quad ,
\label{eq:omega_dw}
\end{equation}

\begin{equation}
    k_{fs}^{\rm FD} = \sqrt{\frac{3}{2} \Omega_m} \ \cdot \frac{a^2H}{68.836} \cdot \left( \frac{1 K}{T_{i,0}} \right) \cdot \left( \frac{m_i}{1eV} \right) \quad ,
\label{eq:k_fd}
\end{equation}

\begin{equation}
    k_{fs}^{\rm BE} = \sqrt{\frac{3}{2} \Omega_m} \ \cdot \frac{a^2H}{61.5688} \cdot \left( \frac{1 K}{T_{i,0}} \right) \cdot \left( \frac{m_i}{1eV} \right) \quad ,
\label{eq:k_be}
\end{equation}

\begin{equation}
    k_{fs}^{\rm DW} = \sqrt{\frac{3}{2} \Omega_m} \ \cdot \frac{a^2H}{68.836} \cdot \left( \frac{1 K}{T_{i,0}} \right) \cdot \left( \frac{m_i}{1eV} \right) \quad .
\label{eq:k_dw}
\end{equation}
We normalize the corresponding expressions to the mass and temperature of a single SM neutrino species. Here, $a$ is the scale factor, $H$ is the Hubble parameter, $m_i$ denotes the mass of the LiMR species in eV, $T_{i,0}$ is its present-day temperature, and $g_i$ denotes the number of internal degrees of freedom of the LiMR species.

\begin{figure}  
  \centering
  \includegraphics[width=\linewidth]{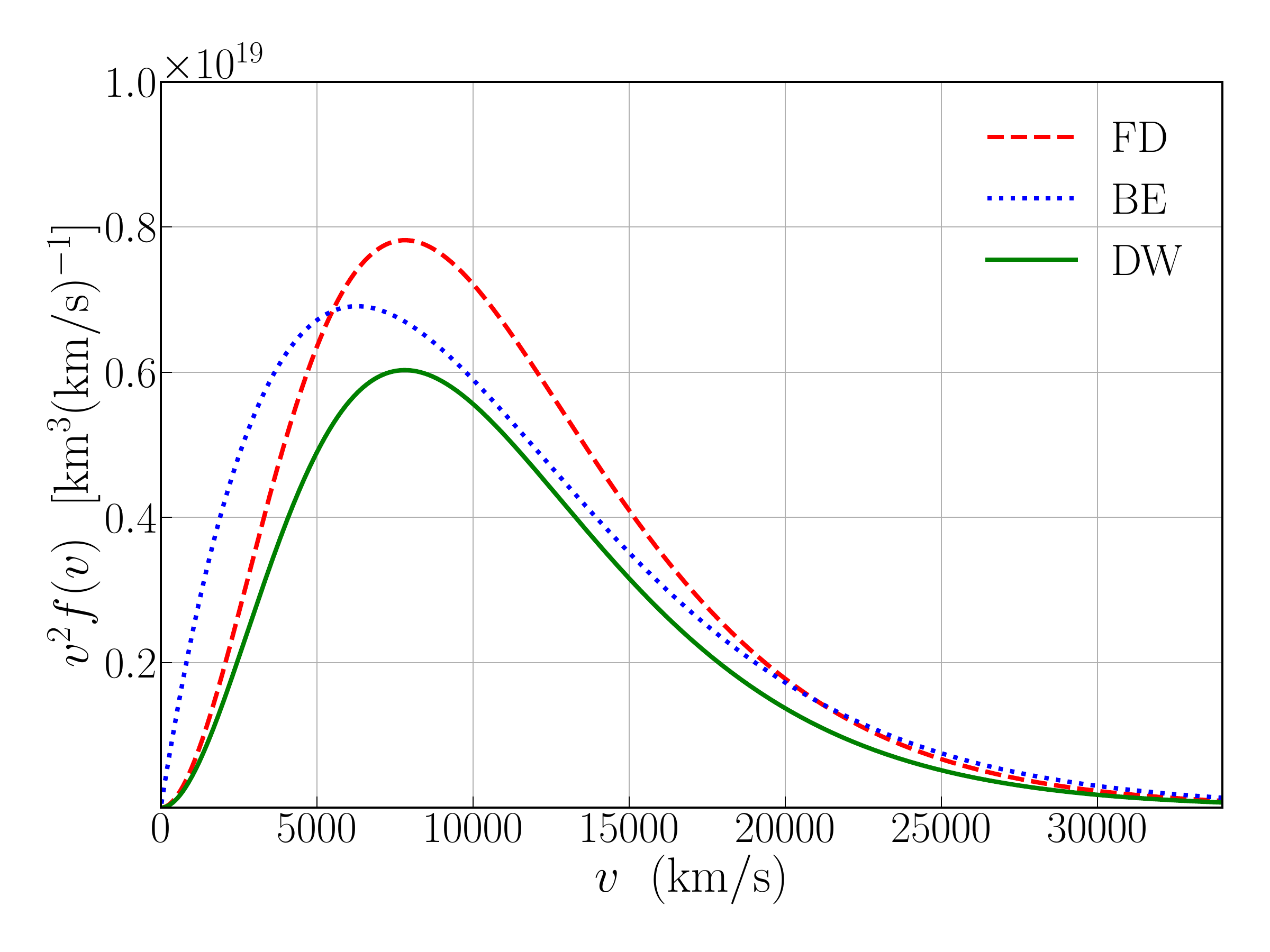}  
  \caption{Comparison of the FD, BE, and DW distribution functions. The red dashed, blue dotted, and green solid curves correspond to the FD, BE, and DW distribution functions, respectively. The distributions are shown for the KO case, in which $k_{\rm fs}$ and $\Omega_{\rm LiMR}$ are held fixed, as adopted throughout the analysis presented in this paper.}
  \label{fig:dist_func}
\end{figure}

To match the linear total matter power spectra of the FD and BE LiMR cosmologies, as well as those of the FD and DW LiMR cosmologies, we match their corresponding free-streaming scales ($k_{\rm fs}$) and LiMR density parameters ($\Omega_{\rm LiMR}$). The details of this prescription are discussed in Appendix \ref{sec:app}. Specifically, we determine the masses and temperatures of the BE and DW LiMRs such that their free-streaming wavenumbers and LiMR density parameters match those of the reference FD model. The corresponding parameters are obtained by solving Eqs.\,\ref{eq:omega_fd}--\ref{eq:k_dw}. The resulting masses, temperatures, and values of $\Omega_{\rm LiMR}$ are listed in Table\,\ref{tab:tab_1}, along with the corresponding values of $\Delta N_{\rm eff}$. The values of $\Delta N_{\rm eff}$ listed in Table\,\ref{tab:tab_1} correspond to the massless (relativistic) limit and can be as large as $\sim 0.71$\,\cite{Xu:2021rwg}. However, for massive LiMRs, a significant fraction of the particles become non-relativistic by the epoch of recombination, substantially reducing their contribution to the radiation energy density and bringing it within current observational bounds. In the current benchmark model the values of $\Delta N_{\rm eff}$ at epoch of recombination reduce to 0.0022, 0.0040, and 0.0022 for FD, BE and DW LiMRs respectively. Figure\,\ref{fig:dist_func} shows the resulting distribution functions for the three LiMR models. The red dashed, blue dotted, and green solid curves represent the FD, BE, and DW distributions, respectively, for models in which the LiMR masses and temperatures are chosen to match $k_{\rm fs}$ and $\Omega_{\rm LiMR}$ to those of the reference FD model. It is important to note that the DW distribution has the same functional form as the FD distribution, but with a different temperature and an overall normalization determined by $\chi$. Consequently, the DW and FD models have similar particle populations across different momentum bins.

\begin{table}[h]
    \centering
    \begin{tabular}{|c|c|c|c|}
    \hline     & \textbf{FD} & \textbf{BE} & \textbf{DW}\\
    \hline    \textbf{Mass} & 1.1 eV & 1.12 eV & 1.43 eV\\
    \hline    \textbf{Temperature} & 1.50 K & 1.71 K & 1.94 K\\
    \hline    \ \textbf{$\Omega_{l,0}$} &\  0.0238 \ & 0.0238 \ & 0.0238 \ \\
    \hline   \  \textbf{$\Delta N_{\rm eff}$} \ & \ 0.71 \ & \ 0.68 \ & \ 0.71 \ \\
    \hline
    \end{tabular}
    \caption{Parameters of the LiMR models used in the simulations. The quoted values of $\Delta N_{\rm eff}$ correspond to the massless (relativistic) limit.}
    \label{tab:tab_1}
\end{table}

\begin{figure*}  
  \centering
  \includegraphics[width=\linewidth]{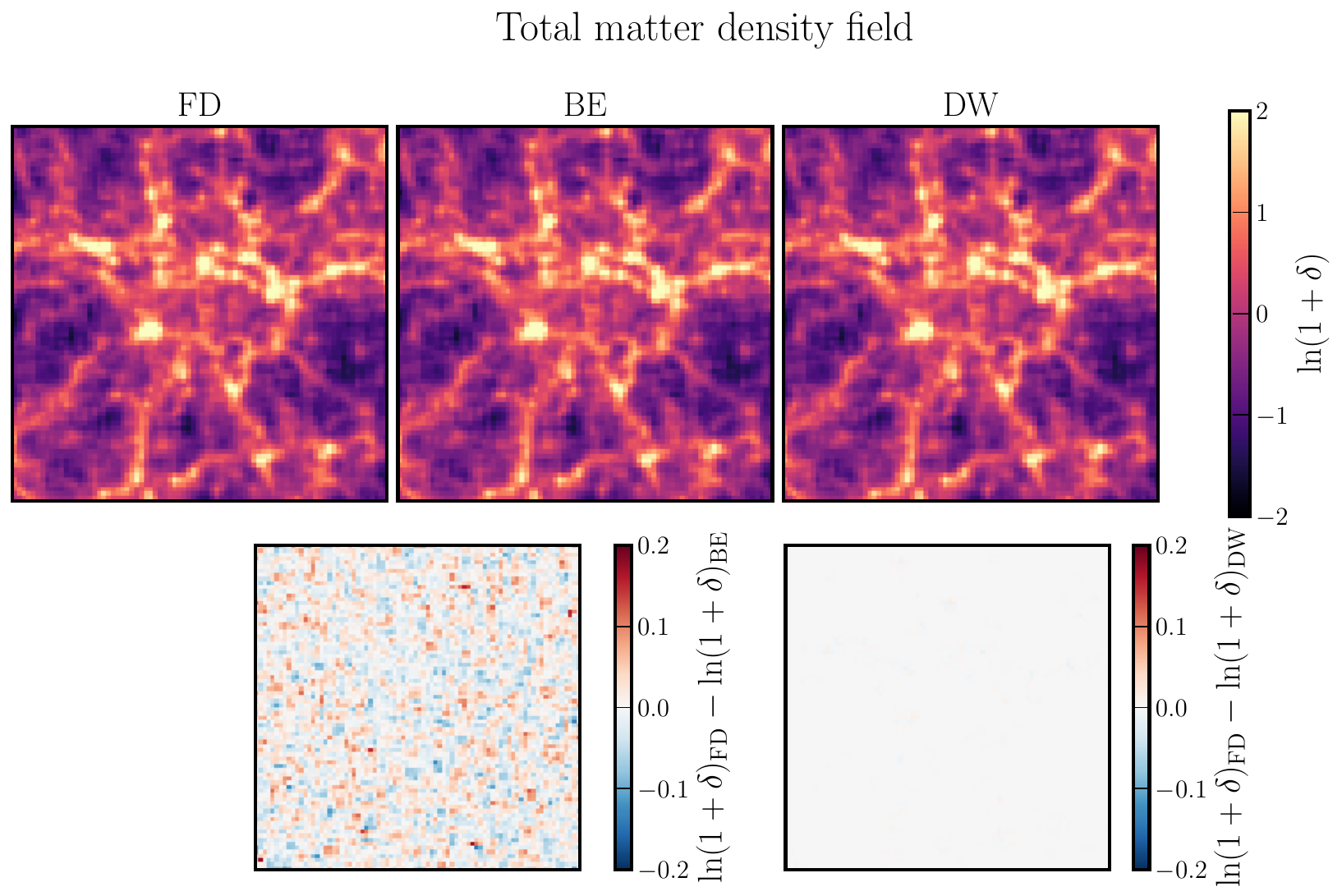}  
  \caption{\textbf{2D projected total matter density fields} obtained by averaging along the z-axis over a slice of width $\sim$20 $h^{-1}\,\mathrm{Mpc}$ for the simulations containing FD, BE and DW LiMRs at $z=0$. \textbf{The top row} shows the projected total matter density fields for the FD (left), BE (center), and DW (right) cases, while \textbf{the bottom row} shows the corresponding density residuals of the BE and DW cases relative to the FD case. The BE–FD residuals are noticeably larger than the DW–FD residuals, indicating that the BE and FD cases exhibit more pronounced differences in their clustering patterns, whereas the FD and DW cases show closely similar spatial distributions.} 
  \label{fig:den}
\end{figure*}

\begin{figure*}  
  \centering
  \includegraphics[width=\linewidth]{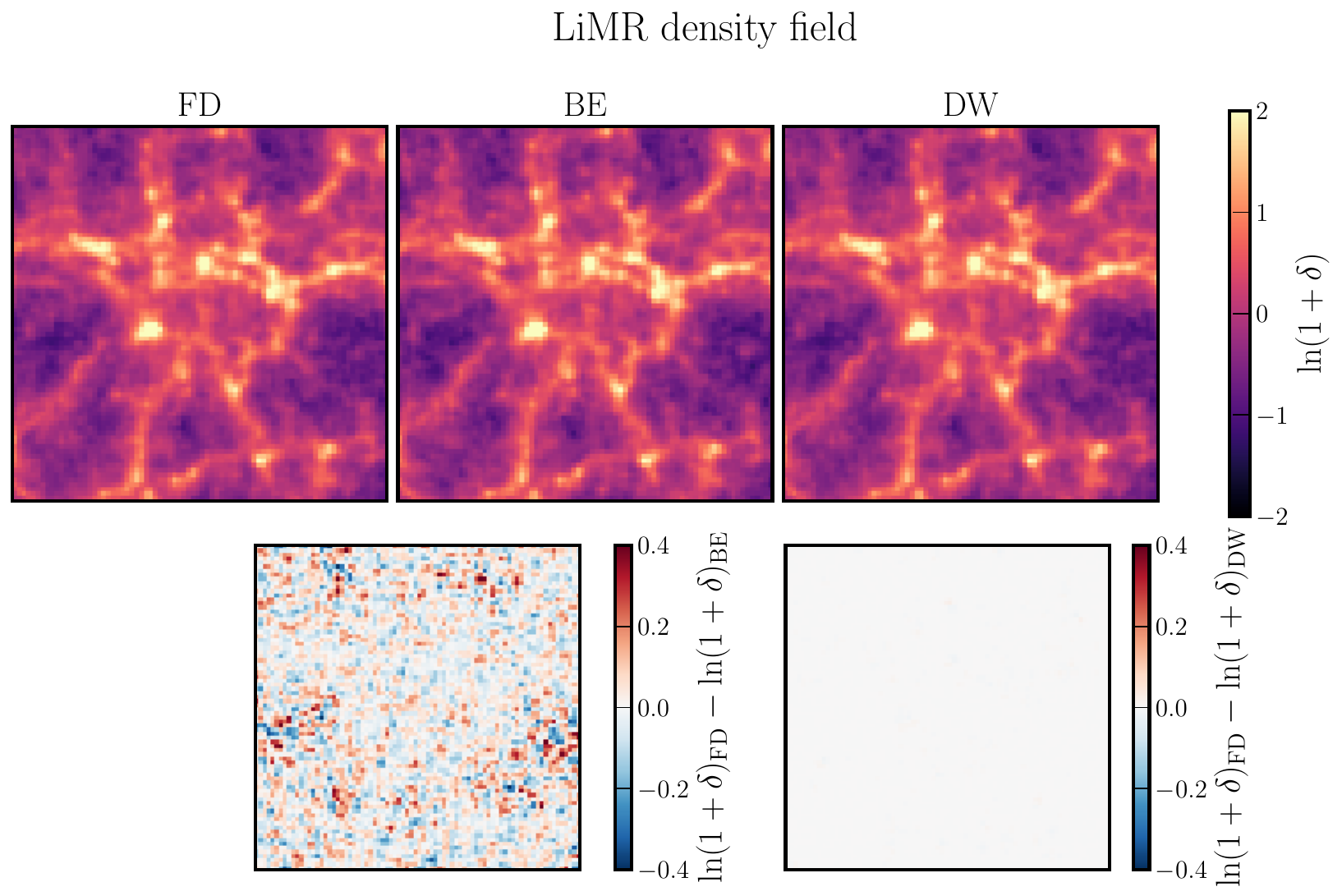}  
  \caption{\textbf{2D projected LiMR density fields} obtained by averaging along the z-axis over a slice of width $\sim$20 $h^{-1}\,\mathrm{Mpc}$ for the simulations containing FD, BE and DW LiMRs at $z=0$. \textbf{The top row} shows the projected LiMR density fields for the FD (left), BE (center), and DW (right) cases, while \textbf{the bottom row} shows the corresponding density residuals of the BE and DW cases relative to the FD case. The BE–FD residuals are noticeably larger than the DW–FD residuals, indicating that the BE and FD cases exhibit more pronounced differences in their clustering patterns, whereas the FD and DW cases show closely similar spatial distributions.} 
  \label{fig:den_l}
\end{figure*}

\subsection{Simulation setup}

We perform N-body simulations in a periodic box of size $1 \ h^{-1}\,\mathrm{Gpc}$, containing $512^3$ particles each for the CDM and two LiMR species. Using our three-fluid simulation setup, we represent the LiMR component with two particle species of identical mass and temperature, designated as the second and third particle components, to reduce statistical noise. The following background cosmological parameters are fixed across all simulations: $\Omega_m = 0.3175$, $\Omega_b = 0.049$ (this contribution is included as CDM particles in the simulations), $\Omega_{\Lambda} = 0.6825$, $h = 0.6711$, $n_s = 0.9624$, and $A_s = 2.13 \times 10^{-9}$. Baryons are not evolved as a separate particle species in the simulations; instead, their contribution to the matter density is included in the collisionless cold component. For a given LiMR model, the density parameter of the CDM component is therefore set by $\Omega_c=\Omega_m-\left(\Omega_b+\Omega_{\rm LiMR}\right)$. The LiMR density parameter is determined from the corresponding particle mass and temperature using the expressions given in Sec\,\ref{sec:Formalism}.

The gravitational softening length is set to $1/40$ of the mean inter-particle separation for both the CDM and LiMR particles. We consider three classes of LiMR models: a fermionic LiMR with a FD distribution, a bosonic LiMR with a BE distribution, and a nonthermal LiMR following the DW distribution. For the FD model, we fix the LiMR mass and temperature to $m_i=1.10\,\mathrm{eV}$ and $T_i=1.50\,\mathrm{K}$, respectively. These relatively large parameter values are chosen to enhance the potential impact of LiMRs on structure formation, thereby making any differences between the three distribution functions more readily discernible. Having established whether such differences arise in the simulations, we subsequently investigate their effects for physically viable parameter values in Sec.\ref{sec:5}. For the BE and DW models, we determine the corresponding masses and temperatures by requiring their free-streaming wavenumbers and LiMR density parameters to match those of the reference FD model. The resulting parameters are summarized in Table~\ref{tab:tab_1}.

\section{Results}
\label{sec:3}

\subsection{Density field}
We perform three cosmological N-body simulations in which LiMRs follow FD, BE, and DW momentum distributions. Each simulation has a box size of $1 \ h^{-1}\,\mathrm{Gpc}$. To compare their spatial clustering, we construct the total matter density field on a $512^3$ grid using the Cloud-in-Cell (CIC) mass-assignment scheme. The individual density fields of CDM and LiMRs are first normalized by their respective mean densities and subsequently combined using their fractional contributions to the total matter density. We then obtain two-dimensional projected density fields by averaging the resulting three-dimensional fields over ten grid cells along the z-axis. For visualization, we extract an $80\times80$ grid-cell patch in the x-y plane and average the density field over ten grid cells along the z-axis. Given the simulation box size and grid resolution, the resulting density maps cover a region of approximately $156.25\times156.25\,(h^{-1}\,\mathrm{Mpc})^2$, with an averaging depth of $19.53\,h^{-1}\,\mathrm{Mpc}$ along the z-axis. The projected fields are smoothed using a two-dimensional Gaussian filter with a standard deviation of 0.60 grid cells and periodic boundary conditions. We plot the natural logarithm of the resulting mean-normalized density field, $\ln(1+\delta)$, where $\delta$ denotes the matter overdensity. The top row of figure\,\ref{fig:den} shows the resulting projected density fields at $z=0$ for the FD, BE, and DW cases. To quantify differences in their clustering patterns, the bottom row shows the residuals obtained by subtracting the logarithmic density fields for the BE and DW cases from that for the FD case. The residuals reveal noticeably larger differences between the BE and FD density fields, whereas the DW and FD fields exhibit very similar clustering patterns. This comparison demonstrates that, despite their nearly degenerate linear clustering properties, the FD and BE cases develop distinct spatial distributions in the nonlinear regime, while the FD and DW cases remain much more closely matched.

In Figure\,\ref{fig:den_l}, we additionally show the projected LiMR-only density fields and their corresponding residuals to examine the differences in the spatial distribution of the relic component independently of CDM. Interestingly, the FD--BE residuals exhibit larger differences in regions with relatively little matter clustering, whereas the differences are less pronounced in the highly clustered regions. This suggests that the LiMR particles already incorporated into virialized structures by $z=0$ exhibit broadly similar clustering behavior in the two cosmologies, while the differences associated with their underlying momentum distributions are more prominent in the relatively diffuse, not-yet-virialized component. Once incorporated into gravitationally bound structures, the dynamics of LiMR particles are increasingly governed by the shared gravitational potential, thereby reducing their sensitivity to the initial momentum distribution. In contrast, particles that have not yet become virialized retain a stronger imprint of their initial phase-space distributions. This indicates that the differences between FD and BE relics are particularly significant in the unvirialized LiMR population, a connection that we investigate further through the velocity distributions and virialization histories in the following section.

\subsection{Matter Power spectrum}

\begin{figure*}  
  \centering
  \includegraphics[width=\linewidth]{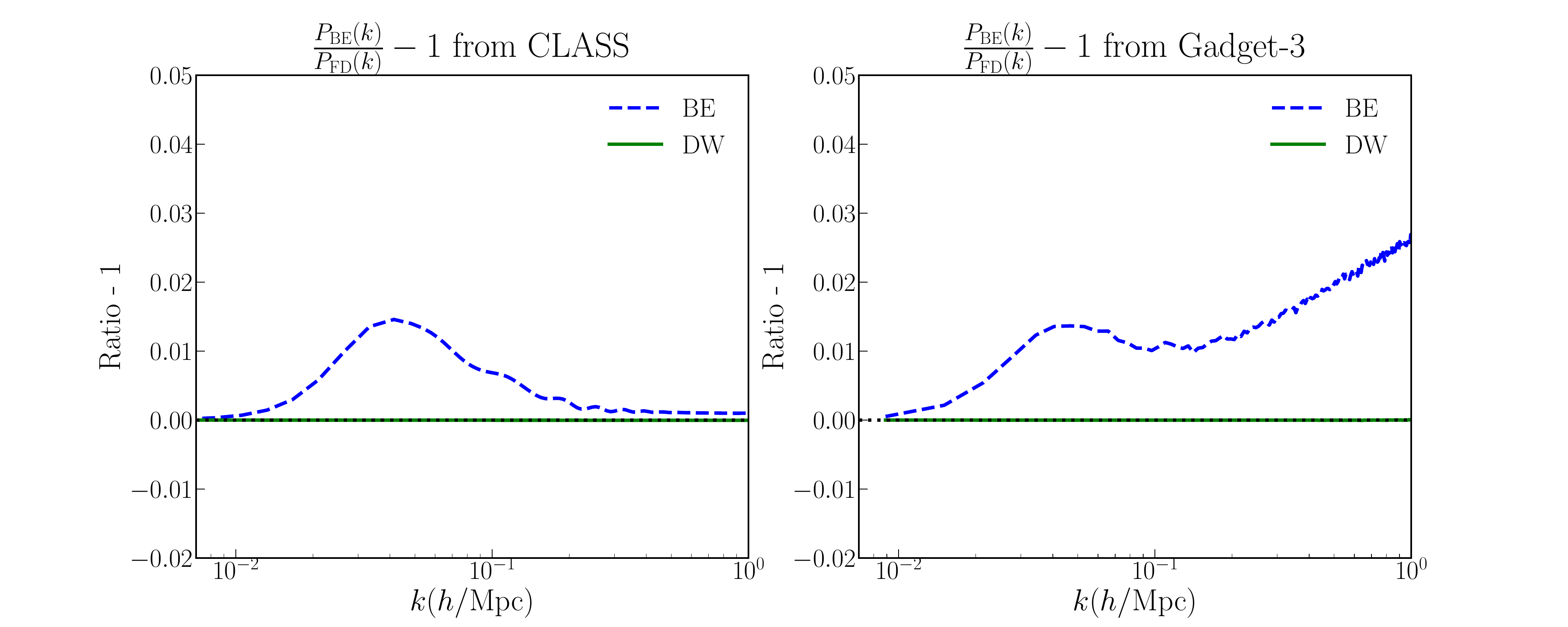}  
  \caption{\textbf{Left panel:} Residuals of the total matter power spectra for the BE (blue dashed) and DW (green solid) cases relative to the FD case, computed using \texttt{CLASS}. \textbf{Right panel:} Corresponding residuals computed from the \texttt{Gadget-3} N-body simulations at redshift $z=0$. The figure compares the residuals obtained from linear theory (using \texttt{CLASS}) with those measured from the nonlinear matter power spectra in the N-body simulations (using \texttt{Gadget-3}).}
  \label{fig:class_0}
\end{figure*}

\begin{figure*}  
  \centering
  \includegraphics[width=\linewidth]{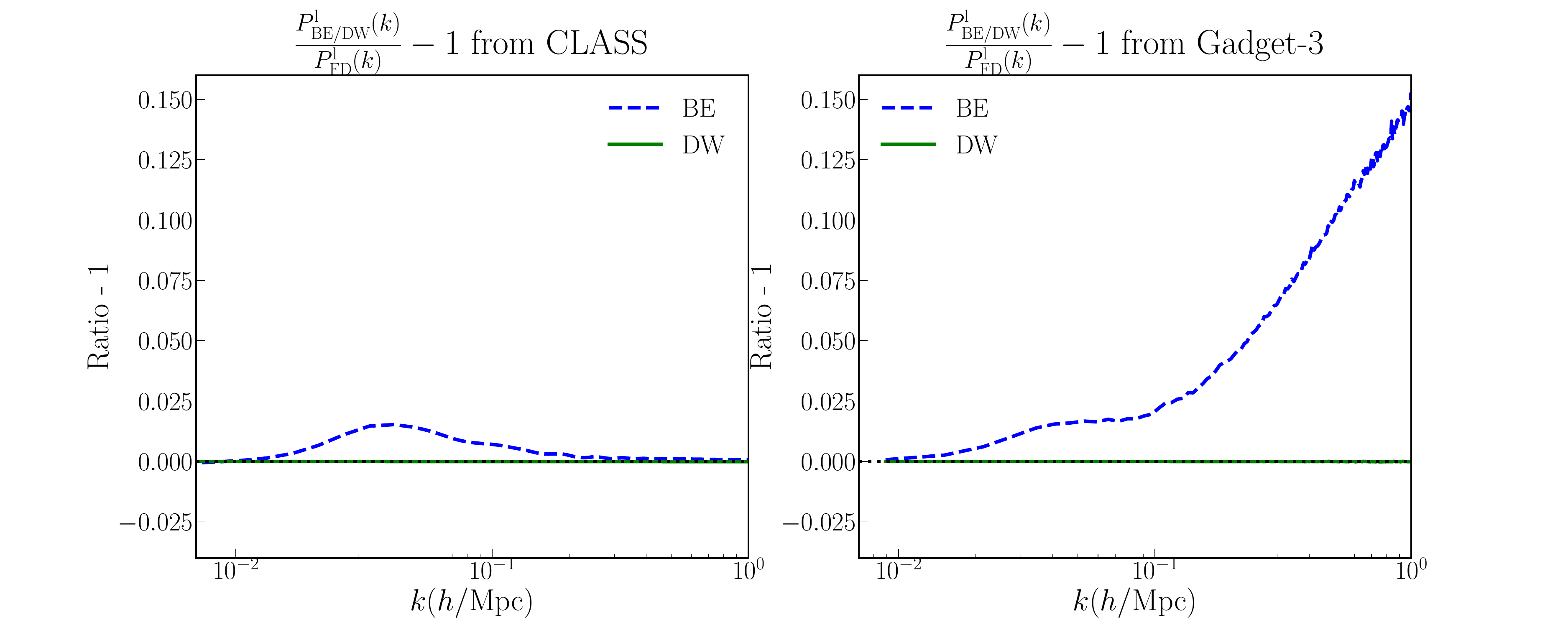}  
  \caption{\textbf{Left panel:} Residuals of the only LiMR power spectra for the BE (blue dashed) and DW (green solid) cases relative to the FD case, computed using \texttt{CLASS}. \textbf{Right panel:} Corresponding residuals computed from the \texttt{Gadget-3} N-body simulations at redshift $z=0$. The figure compares the residuals obtained from linear theory (using \texttt{CLASS}) with those measured from the nonlinear matter power spectra in the N-body simulations (using \texttt{Gadget-3}).}
  \label{fig:class_0_l}
\end{figure*}

In this section, we present the total matter power spectrum for the BE and DW LiMR cosmologies with reference to the FD case. The total matter power spectrum is calculated as:
\begin{equation}
\begin{aligned}
    &  P_m(k) = \langle \delta_m(\vec{k}) \delta_m^*(\vec{k}) \rangle \quad , \\
    \text{where,} \quad & \delta_m(\vec{k})=f_{cb} \delta_{cb}(\vec{k})+f_l \delta_l(\vec{k}) \quad .
\end{aligned}    
\end{equation}
Here, $f_{i}$ and $\delta_{i}$ represent the fractional contribution and matter overdensities of $i^{th}$ species. We construct the initial conditions from the linear matter power spectra obtained with \texttt{CLASS}, choosing parameters so that the total matter power spectra for the three cases, in which the LiMRs follow FD, BE, and DW distribution functions, agree as closely as possible across all redshifts. The three scenarios are also chosen to have similar values of $\Delta N_{\rm eff}$ in the relativistic (massless) regime. Starting from redshift $z=99$, we evolve each model using our modified N-body simulation pipeline and compare the resulting total matter power spectra at $z=0$. Fig.~\ref{fig:class_0} shows the residual of the total matter power spectrum calculated as,
\begin{equation}
    \text{Residual} = \frac{P_{\rm BE  /  DW}(k)}{P_{\rm FD}(k)} - 1 \quad .
    \label{eq:residual}
\end{equation}
The left panel shows the residuals of the linear total matter power spectrum calculated using \texttt{CLASS}. The blue dashed and green solid curves show the residuals for the BE and DW cases, respectively, relative to the FD case. The right panel shows the corresponding residuals of the nonlinear total matter power spectrum obtained from the \texttt{Gadget-3} simulations. While the linear matter power spectra computed with \texttt{CLASS} show no appreciable difference between the FD and BE cases at small scales ($k > 0.1 \ h\,\mathrm{Mpc}^{-1}$), the nonlinear simulations exhibit a difference of approximately 2-3\% in the total matter power spectrum around the same scales. In contrast, the residuals for the DW case remain nearly unchanged between the linear and nonlinear calculations. This behavior is consistent with the similar momentum distributions of the FD and DW LiMR particles at the initial redshift, which lead to nearly identical subsequent clustering behavior.

We further compare the LiMR-only matter power spectra obtained from \texttt{CLASS} with those measured from the N-body simulations. Figure~\ref{fig:class_0_l} shows this comparison for the three distribution functions. The differences between the FD and BE LiMR particle simulations are more pronounced in the LiMR-only power spectrum than in the total matter power spectrum, reaching approximately 12-14\% at small scales ($k \sim 0.8 \ h\,\mathrm{Mpc}^{-1}$). However, there are no significant differences in the residual between FD and DW cases, as expected given their similar particle distributions across momentum bins. Thus, although the models are constructed to have nearly identical linear total matter power spectra, their nonlinear evolution leads to distinguishable signatures in both the total and LiMR-only matter power spectra. The origin of these differences is discussed in detail in section \ref{sec:4}.

\subsection{3D density profiles}
\begin{figure}  
  \centering
  \includegraphics[width=\linewidth]{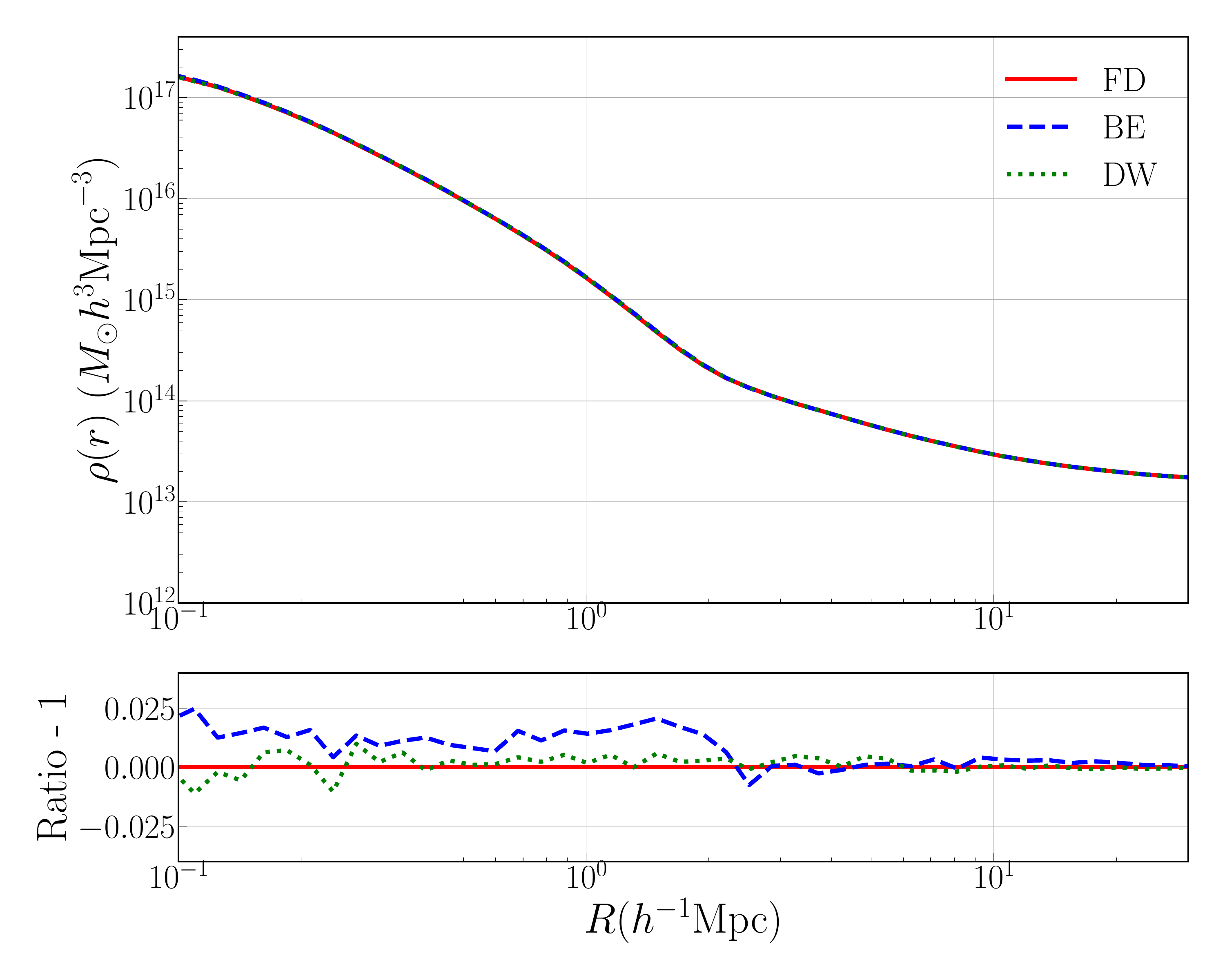}  
  \caption{Comparison of the \textbf{3D density profiles} of halos for the FD (red solid), BE (blue dashed), and DW (green dotted) cases. The \textbf{bottom panels} show the corresponding relative differences of the BE and DW density profiles with respect to the FD case.}
  \label{fig:3D_profile}
\end{figure}

\begin{figure}  
  \centering
  \includegraphics[width=\linewidth]{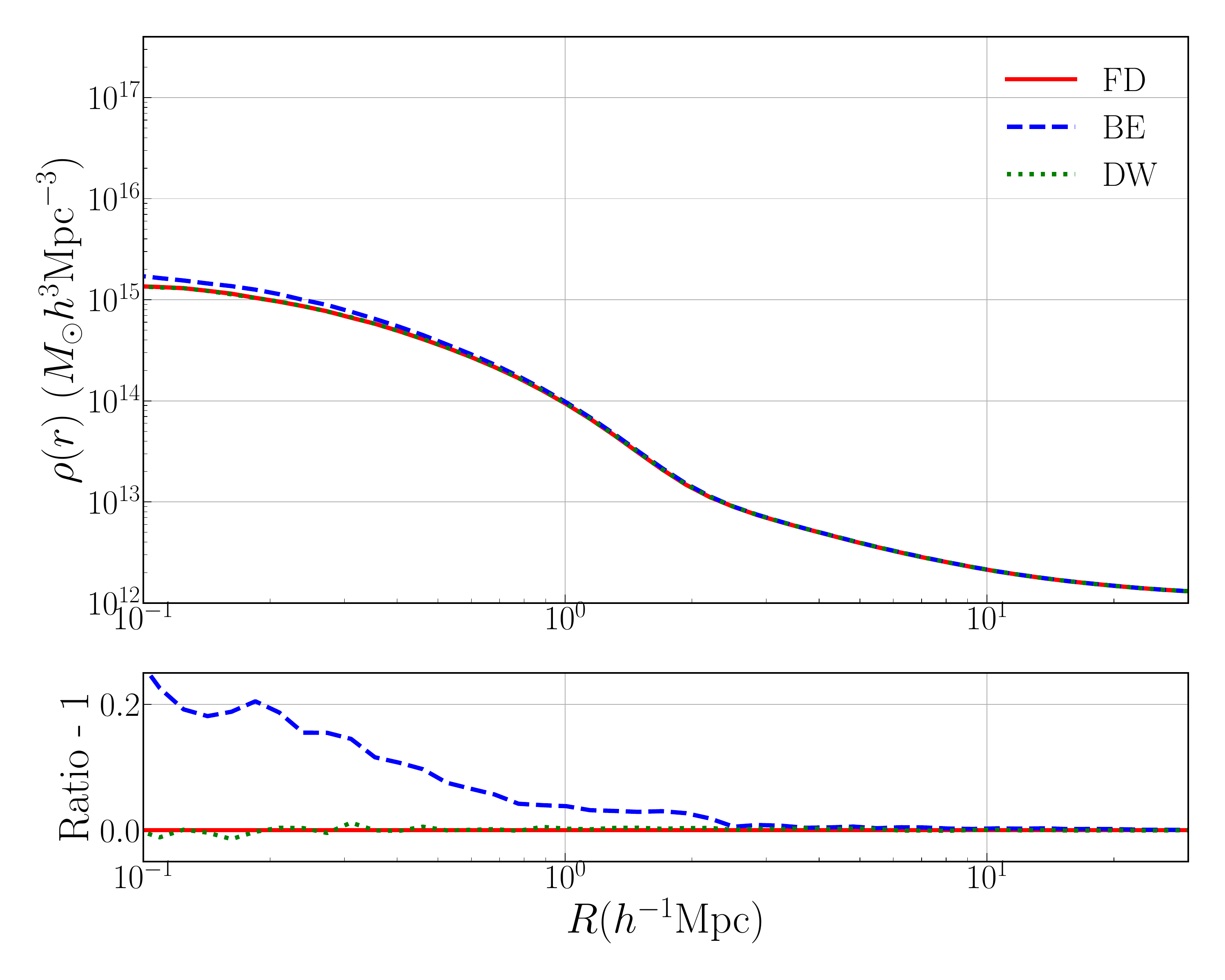}  
  \caption{Comparison of the \textbf{3D density profiles of the LiMR particles} within halos for the FD (red solid), BE (blue dashed), and DW (green dotted) cases. The \textbf{bottom panels} show the corresponding relative differences in the BE and DW LiMR density profiles relative to the FD case. The BE LiMR density profiles exhibit an enhancement of approximately 15--20\% relative to the FD case in the region close to the halo center.}
  \label{fig:3D_profile_l}
\end{figure}

We compute the three-dimensional mass density profiles of dark matter halos to investigate the radial distribution of matter around halo centers \cite{1996ApJ...462..563N, Navarro_1997, Moore_1998}. The spherically averaged density profile is defined as
\begin{equation}
\rho(r) \equiv \frac{1}{4\pi r^2}\frac{dM}{dr} \quad ,
\end{equation}
where $M(r)$ is the total mass enclosed within radius $r$. To measure the density profiles in our simulations, we use the halo centers identified by the \texttt{Rockstar}\,\cite{Behroozi_2012} code. We sort the halos in descending order of their masses and select those ranked between 1000 and 11000. This selection excludes the most massive halos, whose density profiles may be affected by recent mergers and associated disturbances, while providing a sufficiently large sample for a statistical comparison across the different LiMR cosmologies. For each halo, we divide the radial distance from the halo center into 50 logarithmically spaced bins spanning $0.05 \ h^{-1}\,\mathrm{Mpc}$ to $30 \ h^{-1}\,\mathrm{Mpc}$. The mass contained within each radial bin is divided by the corresponding spherical-shell volume,
\begin{equation}
V_{\mathrm{shell}} = \frac{4\pi}{3}\left(r_{i+1}^3-r_i^3\right) \quad ,
\end{equation}
to obtain the density profile. This procedure allows us to compare the radial matter distributions of halos with comparable masses across the different LiMR cosmologies. The \texttt{Rockstar} halo catalogs do not identify LiMR particles as halo particles, and consequently, the halo masses reported by the catalogs do not include their contribution. We therefore retain the halo centers identified by \texttt{Rockstar} and independently compute the density contributions from the CDM and LiMR particles around these centers. The total density profile is then given by
\begin{equation}
    \rho_{\mathrm{total}}(r) = \rho_{cb}(r) + \rho_l(r) \quad ,
\end{equation}
where $\rho_{cb}(r)$ and $\rho_l(r)$ denote the density contributions from the CDM and LiMR particles, respectively, in each radial bin.
Figure\,\ref{fig:3D_profile} shows the resulting total three-dimensional density profiles for a sample of 10,000 halos for the different LiMR distribution functions. The LiMR component contributes less efficiently to the central regions of the halos than the CDM component, resulting in a lower central density than would be obtained if the LiMRs clustered identically to CDM. We find a difference of approximately 2\% in the total density profiles between the FD and BE cases, whereas the DW and FD profiles remain indistinguishable. The differences are more pronounced when considering the LiMR component separately. Figure\,\ref{fig:3D_profile_l} shows the LiMR-only density profiles for the three distribution functions. The BE model exhibits an enhancement of approximately 20\% relative to the FD model toward the inner regions of the halos, while the DW and FD profiles remain indistinguishable. This indicates that for halos of comparable mass, BE-distributed LiMRs contribute more strongly to the density in the central regions than their FD counterparts do. The enhanced central LiMR density in the BE case suggests that these particles are more efficiently incorporated into the halo environment. The physical origin of this difference is investigated in the following section.

\section{Physical interpretation of the results}
\label{sec:4}

\subsection{Velocity evolution with redshift}

\begin{figure*}  
  \centering
  \includegraphics[width=\linewidth]{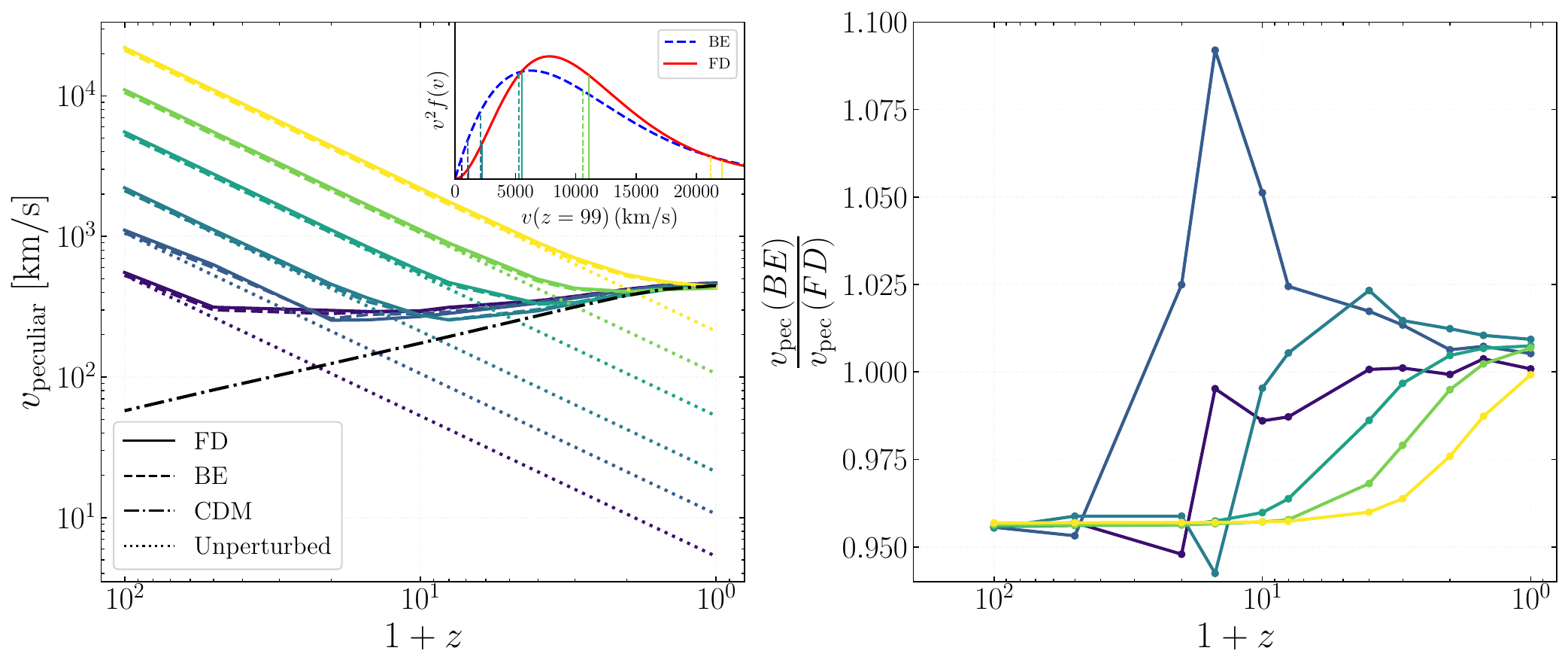}  
  \caption{\textbf{Left panel--Velocity tracking by initial momentum bin:} Evolution of the LiMR particle velocities as a function of redshift for different initial momentum bins. We divide the LiMR particles into momentum bins at the initial redshift and track the subsequent evolution of each bin. \textbf{The inset plot} shows the various momentum bins which correspond to different multiples of the average thermal velocities for FD and BE particles at the initial redshift as discussed in the text. The solid and dashed curves correspond to the FD and BE LiMR cases, respectively, while the dotted curves show the corresponding unperturbed velocities expected in the absence of gravitational clustering. The black dash-dotted curve denotes the velocity of the CDM particles. The deviation of the evolved LiMR velocities from their corresponding unperturbed values quantifies the effect of gravitational infall into the dark-matter potential wells for the FD and BE cases. \textbf{Right panel--Ratio of LiMR particle velocities in the FD and BE simulations as a function of redshift.} The ratio of the evolved FD and BE velocities corresponding to the solid and dashed curves, respectively, in the preceding figure is shown for each initial momentum bin. At high redshifts, the ratio is below unity, reflecting the lower initial velocities of the BE LiMR particles relative to their FD counterparts. The ratio approaches unity at lower redshifts, indicating that the velocities of the FD and BE LiMR particles become increasingly similar as they evolve toward the CDM velocity. This convergence indicates the onset of gravitational clustering and virialization of the LiMR particles within dark-matter potential wells.}
  \label{fig:vel_both}
\end{figure*}

To investigate the origin of the difference in the nonlinear matter power spectra, we examine the redshift evolution of the LiMR particle velocities and the corresponding onset of virialization in the FD and BE cosmologies. This analysis is motivated by Fig.~\ref{fig:3D_profile_l}, which shows that a non-negligible population of LiMR particles is present within the regions associated with virialized dark matter halos. We therefore investigate whether differences in the initial velocity distributions of the two LiMR species lead to different histories of gravitational infall and virialization. Since LiMRs are light relics, their thermal velocities can be large at early times, suppressing their ability to cluster on scales below their characteristic free-streaming scale. Differences in these velocities can therefore affect the subsequent nonlinear clustering of the LiMR component.

We first compare the velocity distributions of the FD and BE LiMR particles at the initial redshift, $z=99$. We find that the mean particle speed is larger for the FD distribution than for the BE distribution, $\langle | \vec{\textbf{v}}_{\rm FD}|\rangle > \langle |\vec{\textbf{v}}_{\rm BE}|\rangle$ with mean speeds of $11072 \ \mathrm{km/s}$ and $10587 \ \mathrm{km/s}$, respectively. The corresponding mean speeds therefore differ by approximately 4.6\,\%. In contrast, the root-mean-square (rms) speeds, $v_{\rm rms} = \sqrt{\left\langle |\mathbf{v}|^2\right\rangle}$
agree to within 0.1\,\%. By $z=0$, the difference in the mean speeds has largely disappeared, with both the mean and rms speeds of the FD and BE LiMR particles agreeing to within approximately 1\,\%. The convergence of the velocity statistics at late times indicates that the difference in the nonlinear clustering cannot be attributed simply to a persistent difference in the overall velocity scale. We therefore investigate the redshift evolution of particles originating from different parts of the initial velocity distribution. We characterize the initial thermal velocities of the LiMR particles at $z=99$ using their mean speed, $\langle|\vec{\textbf{v}}|\rangle$, separately for the FD and BE cases. We then define six velocity bins centered at $v_i = [0.05, 0.10, 0.20, 0.50, 1.00, 2.00] \langle|\vec{\textbf{v}}|\rangle$ where the mean speed is evaluated separately for each distribution. For each central velocity $v_i$, we identify and retain the particle IDs whose initial speeds lie within $\pm5\,\%$ of $v_i$. The centers of these velocity bins are shown in the inset plot of figure\,\ref{fig:vel_both}. These subsets allow us to follow particles originating from different regions of the initial velocity distribution throughout the subsequent evolution. As a reference, we also consider the evolution of an unperturbed particle population. In the absence of gravitational perturbations from structure formation, the physical momentum of a freely propagating non-relativistic particle redshifts as $p\propto a^{-1}$, and hence its velocity scales approximately as $v(z)\propto (1+z)$. We refer to this scaling as the unperturbed velocity evolution. We track the particle IDs selected in each of the six initial velocity bins and measure their velocities at $z$ = [99, 49, 19, 14, 9, 7, 3, 2, 1, 0.5, 0]. Comparing the measured evolution with the unperturbed scaling allows us to identify the epochs at which the particle velocities begin to deviate from free expansion due to gravitational interactions and structure formation.

The resulting redshift evolution is shown in the left panel of Fig.\,\ref{fig:vel_both}. The velocity evolution of the LiMR particles across the different initial velocity bins is shown by the solid and dashed curves for the FD and BE cases, respectively. The dotted curves show the corresponding unperturbed velocity evolution, obtained by redshifting the initial particle velocities as $v\propto(1+z)$. The black dash-dotted curve shows the velocity evolution of the CDM particles in the simulation. The CDM particles have relatively small initial velocities at $z=99$ and subsequently acquire kinetic energy through gravitational collapse and the formation of dark matter halos. Consequently, their characteristic velocities increase as structure formation proceeds, eventually approaching the characteristic velocities of the virialized halo population. In contrast, the LiMR particles begin with substantially larger thermal velocities, which decrease as the universe expands. At early times, their evolution follows the unperturbed scaling reasonably closely, indicating that their trajectories are dominated by the Hubble expansion and their initial thermal motion. As structure formation progresses and the LiMR velocities decrease, gravitational interactions with the developing CDM potential wells increasingly modify their trajectories. This transition is manifested as a departure of the measured LiMR velocities from the corresponding unperturbed curves in Fig.~\ref{fig:vel_both}. Once LiMR particles become dynamically incorporated into the halo environment, their characteristic velocities approach those of the CDM particles. The convergence of the LiMR and CDM velocity evolution therefore provides an indication of the onset of LiMR virialization and is consistent with the virialization criterion introduced above. Importantly, this transition occurs at different epochs for particles originating from different initial velocity bins: particles with lower initial velocities depart from the unperturbed evolution earlier, whereas particles with higher initial velocities remain close to the unperturbed evolution for a longer period before becoming affected by nonlinear structure formation.

\begin{figure}  
  \centering
  \includegraphics[width=\linewidth]{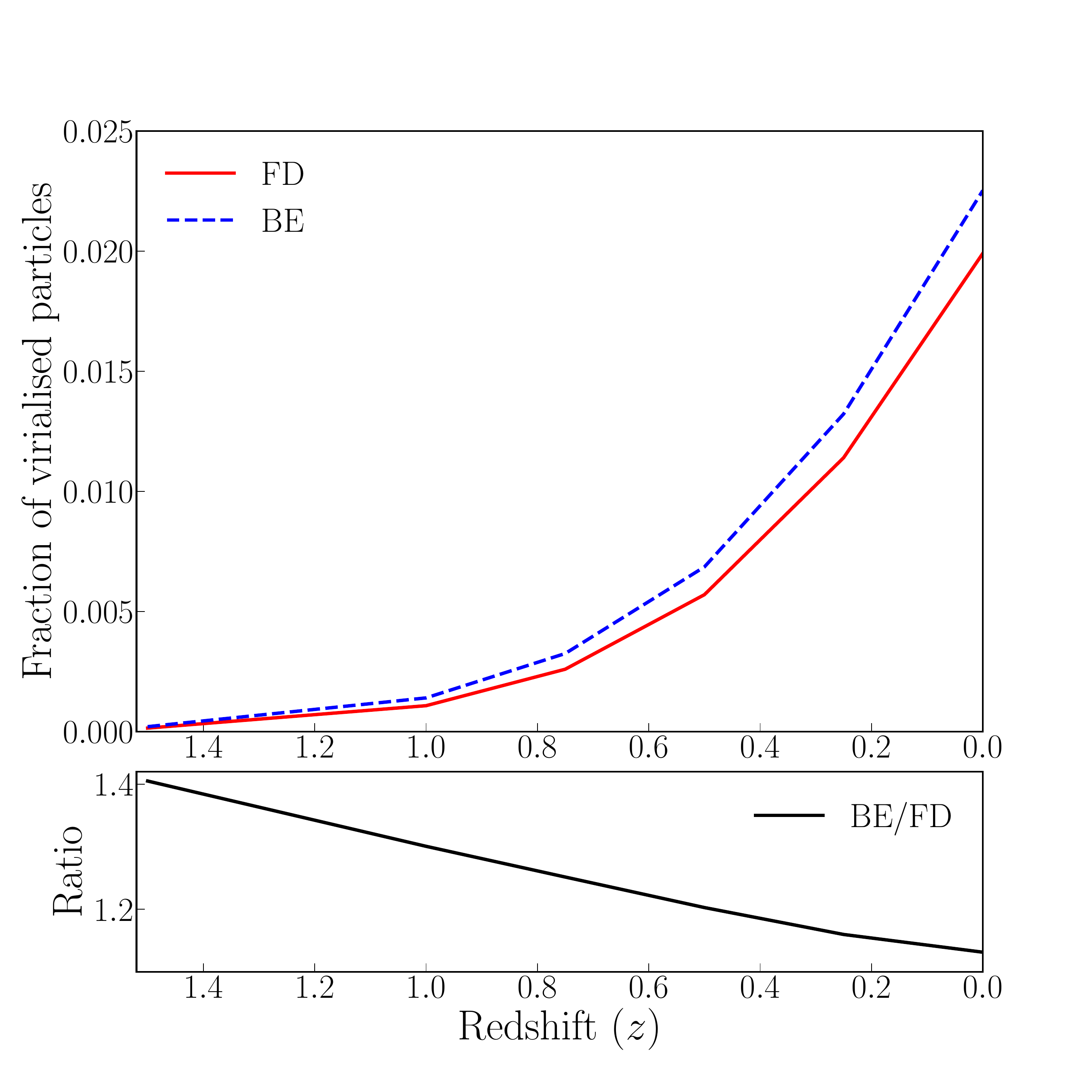}  
  \caption{\textbf{Top panel:} Fraction of LiMR particles that have virialized within dark-matter halos, according to the virialization criterion defined in the text, as a function of redshift for the FD and BE cases. \textbf{Bottom panel:} Ratio of the virialized LiMR fractions in the BE and FD cases, quantifying the relative abundance of virialized BE LiMR particles with respect to the FD case as a function of redshift.}
  \label{fig:frac_vir}
\end{figure}

To quantify the difference between the FD and BE cases, we additionally consider the ratio of the corresponding particle velocities. The right panel of figure\,\ref{fig:vel_both} shows the ratio of the FD and BE velocities for the six initial velocity bins. At $z=99$, the ratio is approximately 0.96, reflecting the lower initial velocities of the BE particles relative to the FD particles. As the particles evolve toward a lower redshift, the velocity ratio approaches unity as both populations become increasingly influenced by the same gravitational potential wells. By $z=0$, the velocities in the corresponding FD and BE bins are nearly identical. The redshift at which the velocity ratio approaches unity depends on the initial velocity bin. For particles in the highest-velocity bin, shown in cyan, the FD and BE velocities remain different over a larger redshift interval and begin to converge only around $z\sim$3. This indicates that the highest-velocity particles remain less affected by nonlinear structure formation until relatively late times. In contrast, particles in the lower-velocity bins, such as the lowest-velocity bin shown in blue and green, exhibit convergence at an earlier epoch. Thus, particles with lower initial thermal velocities become dynamically associated with the virialized halo population earlier than particles with higher initial velocities. This velocity-dependent evolution provides a direct link between the initial LiMR phase-space distribution and the subsequent history of nonlinear structure formation.

\subsection{Virialization fraction of LiMRs}
To quantify the extent to which LiMR particles become incorporated into virialized dark matter halos, we define an operational criterion for identifying virialized LiMR particles in the simulations. This is necessary because the \texttt{Rockstar} halo finder does not identify LiMR particles as halo members, and therefore the halo catalogs do not directly provide the LiMR contribution to the virialized halo population. We instead use the properties of the CDM halos identified by \texttt{Rockstar} to define a velocity threshold for LiMR particles. For each halo, we use the virial mass $M_{\rm vir}$ and virial radius $R_{\rm vir}$ reported by \texttt{Rockstar}. We calculate the velocities of the CDM particles associated with the halo in the halo center-of-mass frame and determine the 90th percentile of their speed distribution, which we denote by $v_{90}$. We then classify a LiMR particle as virialized according to the criterion $r < R_{\rm vir}$ and $|\vec{\textbf{v}}_{}| < v_{90}$ where $r$ is the distance of the LiMR particle from the halo center and $\vec{\textbf{v}}$ is its velocity relative to the halo center of mass frame. The first condition identifies particles located within the virial radius, while the second selects particles whose speeds are comparable to those of the CDM population occupying the halo. We apply this criterion to the LiMR particles in the \texttt{Gadget-3} snapshots for all \texttt{Rockstar} halos.

Using this criterion, we determine the fraction of LiMR particles that satisfy the virialization conditions at each redshift and compare the resulting evolution of the FD and BE distributions. We define the virialization fraction as
\begin{equation}
     F_{\rm vir} = \frac{N_{\rm LiMR,vir}(z)}{N_{\rm LiMR,total}} ,
\end{equation}
where $\rm N_{LiMR,vir}(z)$ and $\rm N_{\rm LiMR,total}$ are the virialized and the total number of LiMR particles in the simulation. We plot the fraction of virialized LiMR particles as a function of redshift in Fig.~\ref{fig:frac_vir}. The top panel shows the fraction of LiMR particles classified as virialized according to the above criterion, while the bottom panel shows the ratio of the BE and FD fractions. The BE case exhibits a larger virialized fraction than the FD case at intermediate redshifts, with the difference between the two fractions reaching its maximum around $z\sim$1.5. This behavior is consistent with the larger low-velocity population in the BE distribution, which enables more efficient clustering into dark matter halos at earlier times. Towards $z=0$, the difference decreases as the FD population increasingly clusters within dark matter halos, bringing the virialized fractions of the two cases closer together.

\subsection{Total matter power spectrum as a function of redshift}

\begin{figure*}  
  \centering
  \includegraphics[width=\linewidth]{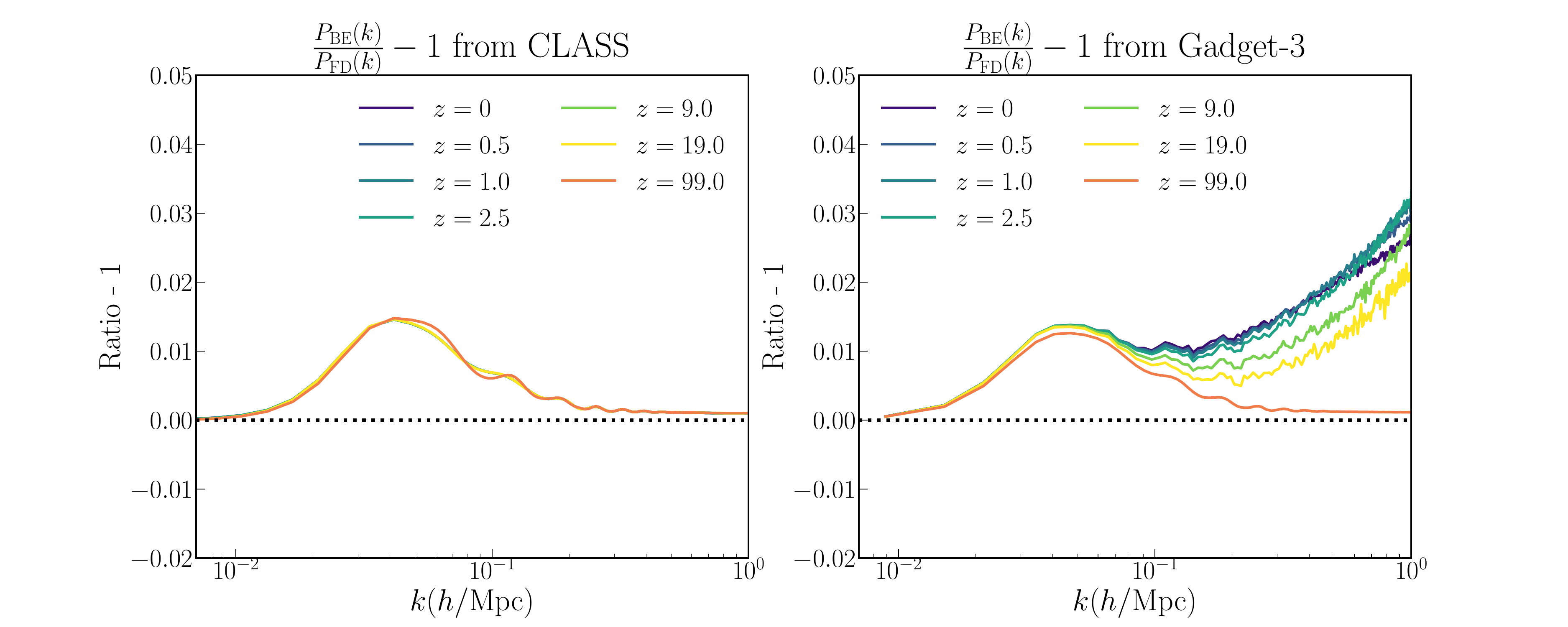}  
  \caption{\textbf{Left panel:} Residuals of the total matter power spectra between the BE and FD LiMR cases, computed using \texttt{CLASS}, for redshifts ranging from $z=99$ to $z=0$. The residual remains approximately unchanged over the entire redshift range. \textbf{Right panel:} Corresponding residuals computed from the \texttt{Gadget-3} N-body simulations at different redshifts. In contrast to the linear results, the nonlinear residual is initially close to zero at $z=99$, increases as the system evolves to lower redshifts, reaches a maximum around $z=2.5$ (red), and subsequently decreases toward $z=0$ (blue).}
  \label{fig:pk_with_z}
\end{figure*}

Finally, we return to the total matter power spectrum and investigate its redshift evolution. Figure~\ref{fig:pk_with_z} compares the residuals between the FD and BE cases obtained from the linear \texttt{CLASS} calculations and the nonlinear \texttt{Gadget-3} simulations. In the left panel, we show the residual of the total matter power spectrum, calculated with \texttt{CLASS} at different redshifts. The residual remains nearly unchanged with redshift, and the two cases remain essentially indistinguishable at small scales ($k > 0.1 \ h\,\mathrm{Mpc}^{-1}$) within the linear calculation. This confirms that the differences between the FD and BE models are not present in the matched linear matter power spectra.

In contrast, the nonlinear results obtained from \texttt{Gadget-3}, shown in the right panel, exhibit a clear redshift dependence. The difference between the FD and BE total matter power spectra develops as the system evolves toward lower redshift, reaches its largest amplitude at $z\simeq2.5$, and subsequently decreases toward $z=0$. This behavior can be understood in terms of the different virialization histories of the two LiMR populations. At the initial redshift, the BE LiMR particles have a lower mean speed than the FD particles, allowing a larger fraction of the BE population to become gravitationally associated with dark matter halos at earlier times. Consequently, the BE LiMRs begin to contribute to nonlinear halo structure formation earlier than the FD LiMRs, producing an enhancement in the total matter power spectrum relative to the FD case.

As the system evolves, the velocities of the FD LiMR particles decrease, and an increasing fraction of the FD population becomes incorporated into the dark matter halos. The difference between the virialized fractions of the two populations therefore decreases at late times, as shown in Fig.~\ref{fig:frac_vir}. Correspondingly, the difference between their nonlinear matter power spectra reaches a maximum around $z\simeq2.5$ and subsequently decreases toward $z=0$. The redshift dependence of the power-spectrum residual therefore traces the difference in the nonlinear virialization histories of the FD and BE LiMR populations. This demonstrates that LiMR distribution functions that are degenerate at the level of linear matter clustering can produce distinguishable signatures during nonlinear structure formation, with the signal evolving significantly with redshift.

\section{Nonlinear signatures near observational constraints}
\label{sec:5}

\begin{figure}  
  \centering
  \includegraphics[width=\linewidth]{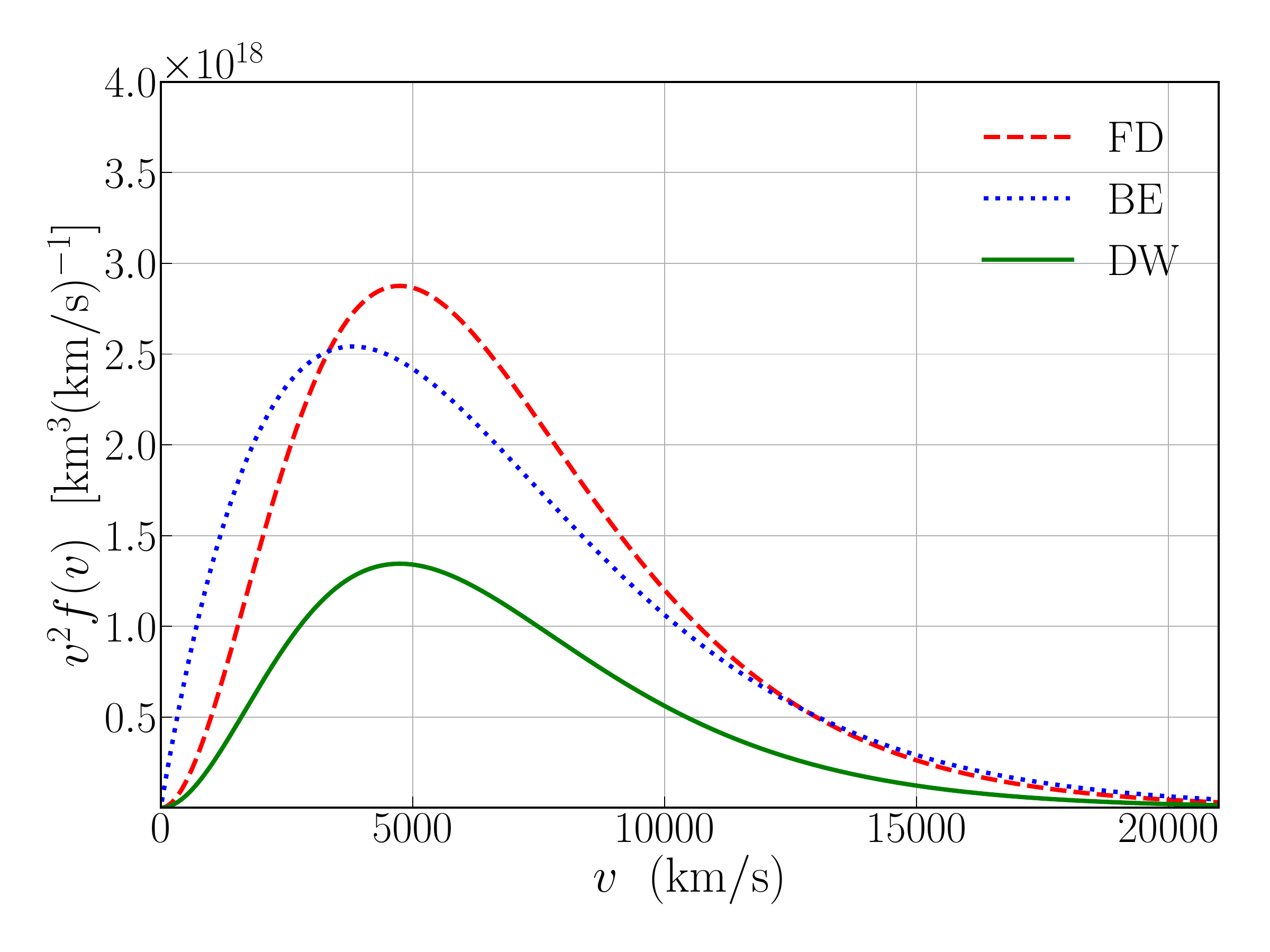}  
  \caption{Comparison of the FD, BE, and DW distribution functions. The red dashed, blue dotted, and green solid curves correspond to the FD, BE, and DW distribution functions, respectively. The distributions are shown for the KO case, in which $k_{\rm fs}$ and $\Omega_{\rm LiMR}$ are held fixed.}
  \label{fig:dist_func_2}
\end{figure}

\begin{figure*}  
  \centering
  \includegraphics[width=\linewidth]{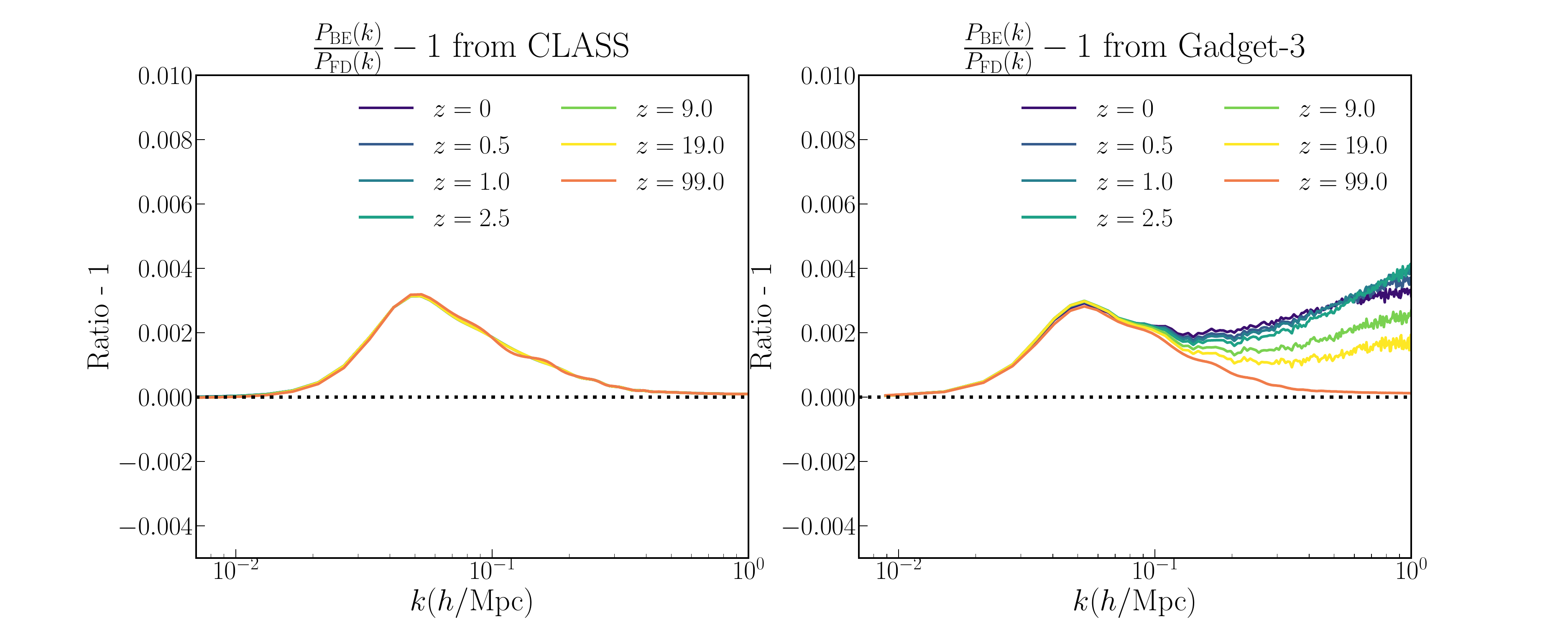}  
  \caption{\textbf{Left panel:} Residuals of the total matter power spectra between the BE and FD LiMR cases, computed using \texttt{CLASS}, for redshifts ranging from $z=99$ to $z=0$. The residual remains approximately unchanged over the entire redshift range. \textbf{Right panel:} Corresponding residuals computed from the \texttt{Gadget-3} N-body simulations at different redshifts. In contrast to the linear results, the nonlinear residual is initially close to zero at $z=99$, increases as the system evolves to lower redshifts, reaches a maximum around $z=2.5$ (red), and subsequently decreases toward $z=0$ (blue).}
  \label{fig:pk_with_z_2}
\end{figure*}

To investigate the signatures of different LiMR distribution functions in the observationally motivated region of parameter space, we consider cosmological constraints obtained by Xu et al.\,\cite{Xu:2021rwg} using CMB, weak-lensing, and full-shape galaxy clustering observations. Although their analysis incorporates quasi-linear corrections to the galaxy power spectrum, the effects of LiMRs and massive neutrinos are treated at linear order, without accounting for their nonlinear dynamical interactions with CDM. Xu et al. found that, in the minimum-temperature scenario ($T_i=0.91\,\mathrm{K}$), the upper mass limit for a Dirac-fermion relic is approximately $1.1\,\mathrm{eV}$ at the 95\% C.L., with the maximum allowed mass decreasing as the relic temperature increases. Motivated by these constraints, we consider a reference FD cosmology with $m_i=1.10\,\mathrm{eV}$ and $T_i=0.91\,\mathrm{K}$, corresponding to a benchmark close to the 95\% C.L. exclusion boundary. The corresponding masses and temperatures of the BE and DW LiMRs are listed in Table\,\ref{tab:tab_2}. As in the previous analysis, we choose these parameters such that the free-streaming scales ($k_{\rm fs}$) and LiMR density parameters ($\Omega_{\rm LiMR}$) are matched across the three cosmologies. The corresponding distribution functions are shown in Fig.\,\ref{fig:dist_func_2}. We perform cosmological N-body simulations for these models and compare the residuals in the total matter power spectra obtained from \texttt{CLASS} and \texttt{Gadget-3}, as discussed in Appendix \ref{sec:app}. Figure\,\ref{fig:pk_with_z_2} shows that, although the results exhibit trends similar to those obtained for the higher-temperature benchmark, the differences in the nonlinear total matter power spectrum are substantially reduced, reaching only $\sim 0.3\%$ on small scales, compared to $\sim 3\%$ in the previous simulations. This reduction is primarily due to the lower LiMR abundance, which is approximately 4.5 times smaller than in the higher-temperature benchmark. The same figure shows the redshift evolution of the residuals between the FD and BE cosmologies. The differences continue to increase toward lower redshifts, indicating that the qualitative effects of nonlinear gravitational evolution persist even for LiMR parameters close to the observational constraints, albeit with a significantly reduced amplitude. This implies that unless the power spectrum is measured at sub-percent precision, distinguishing LiMR distributions will be difficult from cosmological measurements.

A related investigation of nonlinear structure formation with nonthermal LiMRs was presented in Ref.\,\cite{Banerjee:2022era}. In Appendix A of that work, the authors compared a fiducial nonthermal LiMR model produced via particle decays with models that follow DW and Gaussian velocity distributions, while keeping their linear-theory predictions matched. They found that the nonlinear total matter power spectrum of the Dodelson--Widrow model remains close to that of the fiducial nonthermal model, whereas the Gaussian distribution produces more pronounced differences on small scales, owing to its reduced population of low-velocity particles. However, this comparison was limited to the total matter power-spectrum ratio at $z=0$ and the corresponding weak-lensing excess surface density profiles, without examining the redshift evolution of the power-spectrum residuals. The present work extends this investigation by explicitly tracking the redshift evolution of nonlinear power-spectrum residuals across different LiMR distribution functions, thereby providing additional insight into how their distinct velocity distributions influence structure formation over cosmic time.

\begin{table}[h]
    \centering
    \begin{tabular}{|c|c|c|c|}
    \hline     & \textbf{FD} & \textbf{BE} & \textbf{DW}\\
    \hline    \textbf{Mass} & 1.1 eV & 1.12 eV & 2.35 eV\\
    \hline    \textbf{Temperature} & 0.91 K & 1.04 K & 1.94 K\\
    \hline    \ \textbf{$\Omega_{l,0}$} &\  0.0053 \ & 0.0053 \ & 0.0053 \ \\
    \hline   \  \textbf{$\Delta N_{\rm eff}$} \ & \ 0.096 \ & \ 0.092 \ & \ 0.096 \ \\
    \hline
    \end{tabular}
    \caption{Parameters of the LiMR models used in the simulations. The two LiMR species in each simulation have identical masses and temperatures. The quoted values of ($\Omega_{\rm LiMR}$) and ($\Delta N_{\rm eff}$) denote the total contributions from the two LiMR species.}
    \label{tab:tab_2}
\end{table}

\section{Conclusion}
\label{sec:6}

In this work, we employed an N-body simulation pipeline, developed in \cite{zmw5-935r}, to investigate whether the phase-space distribution of LiMRs can leave observable signatures on nonlinear scales, when these cosmologies are nearly indistinguishable in linear theory. We considered LiMRs following the Fermi-Dirac (FD), Bose-Einstein (BE), and Dodelson-Widrow (DW) distribution functions and constructed cosmologies with closely matched values of $\Delta N_{\rm eff}$ and nearly identical linear total matter power spectra. This provides a controlled framework for isolating the effects of the underlying LiMR distribution function on nonlinear structure formation. Our simulations demonstrate that this degeneracy is broken during nonlinear evolution. Although the linear total matter power spectra of the different models are nearly identical, the FD and BE cases develop measurable differences in their nonlinear matter clustering. At $z=0$, we find a difference of approximately 2--3\% in the total matter power spectrum at small scales, while the difference is enhanced to approximately 12--14\% in the LiMR-only power spectrum around $k \sim 1 \ h\,\mathrm{Mpc}^{-1}$. The corresponding 3D density profiles further show that the differences are more pronounced in the LiMR component than in the total matter distribution, indicating that the relic component retains information about its underlying phase-space distribution that can be partially diluted when combined with the dominant CDM component.

We find that the origin of this difference is linked to the distinct velocity distributions of the FD and BE relics and to their subsequent nonlinear evolution. At the initial redshift, the BE LiMR population has a lower mean particle speed than the FD population, despite the two distributions having nearly identical root-mean-square speeds. As structure formation proceeds, this difference leads to distinct histories of LiMR incorporation into the gravitationally bound regions of dark matter halos. According to our virialization criterion, the BE population becomes associated with halos more efficiently than the FD population at earlier times. The difference in the virialized fractions subsequently decreases toward lower redshift, as the FD population also becomes increasingly incorporated into halos. The redshift evolution of the nonlinear power-spectrum difference follows the same qualitative behavior, reaching its largest amplitude at intermediate redshift before decreasing toward $z=0$. In contrast, the FD and DW cases exhibit substantially smaller differences in their nonlinear clustering properties. This behavior is expected from the relation between the two distributions considered here: the DW distribution differs from the FD distribution primarily through an overall normalization, while retaining the same momentum dependence. Consequently, when the corresponding cosmological parameters are matched, the nonlinear evolution of the two populations remains closely similar. This comparison further supports the interpretation that it is the shape of the LiMR momentum distribution, rather than simply its overall abundance or contribution to $\Delta N_{\rm eff}$, that drives the differences observed between the FD and BE cases.

An important consideration is that the benchmark with mass $m_X=1.1 \ \mathrm{eV}$ and present-day temperature $T_X^{(0)}=1.50 \ \mathrm{K}$ lies outside the parameter space allowed at the 95\% C.L. by current cosmological constraints, which treat the effects of LiMR perturbations at linear order. To examine the implications of these results closer to the observational constraints, we also consider a Dirac-fermion LiMR with $m_X=1.1 \ \mathrm{eV}$ and $T_X^{(0)}=0.91 \ \mathrm{K}$, corresponding to the minimum-temperature scenario discussed in Ref.\,\cite{Xu:2021rwg}. In this case, the difference in the nonlinear total matter power spectrum is substantially reduced to approximately 0.3\%. Thus, although the nonlinear signatures of different LiMR momentum distributions persist near the observational mass-temperature boundary, their impact on the total matter clustering becomes considerably smaller.

Our results demonstrate that nonlinear structure formation can retain information about the underlying phase-space distributions of LiMRs that is not captured by their nearly degenerate linear matter power spectra. However, the magnitude of these signatures depends strongly on the relic parameters and becomes substantially suppressed near the observationally allowed mass-temperature boundary. Establishing whether such differences can be exploited to distinguish between different LiMR distributions observationally will therefore require additional statistical probes of the nonlinear matter distribution.
In particular, higher-order and non-Gaussian clustering statistics offer promising avenues for further investigation. These include the bispectrum, which probes the three-point correlations of the density field\,\cite{Ruggeri_2018, Hahn:2019zob}; the one-point probability distribution function (PDF) of the matter density, which captures information about different density environments beyond that contained in the power spectrum\,\cite{Gough:2021hlr, 10.1093/mnras/staa1155}; and $k$-nearest-neighbour ($k$NN) distributions, which are sensitive to the hierarchy of higher-order correlations and provide an efficient means of characterizing nonlinear clustering\,\cite{10.1093/mnras/staa3604, 10.1093/mnras/stab961, Banerjee:2022whc}. Similarly, weak-lensing observables, including higher-order statistics of the lensing field, could provide complementary probes of the nonlinear signatures of LiMRs\,\cite{10.1093/mnrasl/slad143, MUNSHI200867, Banerjee:2022era, Banerjee:2019omr, Nascimento:2025bax}. Future work incorporating larger simulation volumes, a broader range of LiMR masses and temperatures, and these additional observables will be important for assessing the observational detectability of the effects identified here and for translating nonlinear structure-formation signatures into constraints on the phase-space properties of light relics.

\section*{ACKNOWLEDGMENTS}
AB’s work was partially supported by Grants SRG/2023/000378 and ANRF/ARGM/2025/000301/TS from the Anusandhan National Research Foundation (ANRF) India. VS acknowledges financial support from the University Grants Commission (UGC), India, through the UGC–SRF fellowship. The authors acknowledge the PARAMBrahma Facility under the National Supercomputing Mission, Government of India, at the Indian Institute of Science Education and Research, Pune, for providing the computing resources for this work. We also acknowledge the use of the Pylians\,\cite{2018asclsoft11008V} library for numerical analysis, and thank its developers for making it publicly available. This work also made extensive use of NumPy\,\cite{harris2020array}, Scipy\,\cite{virtanen2020scipy}, and Matplotlib\,\cite{hunter2007matplotlib} for data processing and visualization.

\newpage

\begin{figure}  
  \centering
  \includegraphics[width=\linewidth]{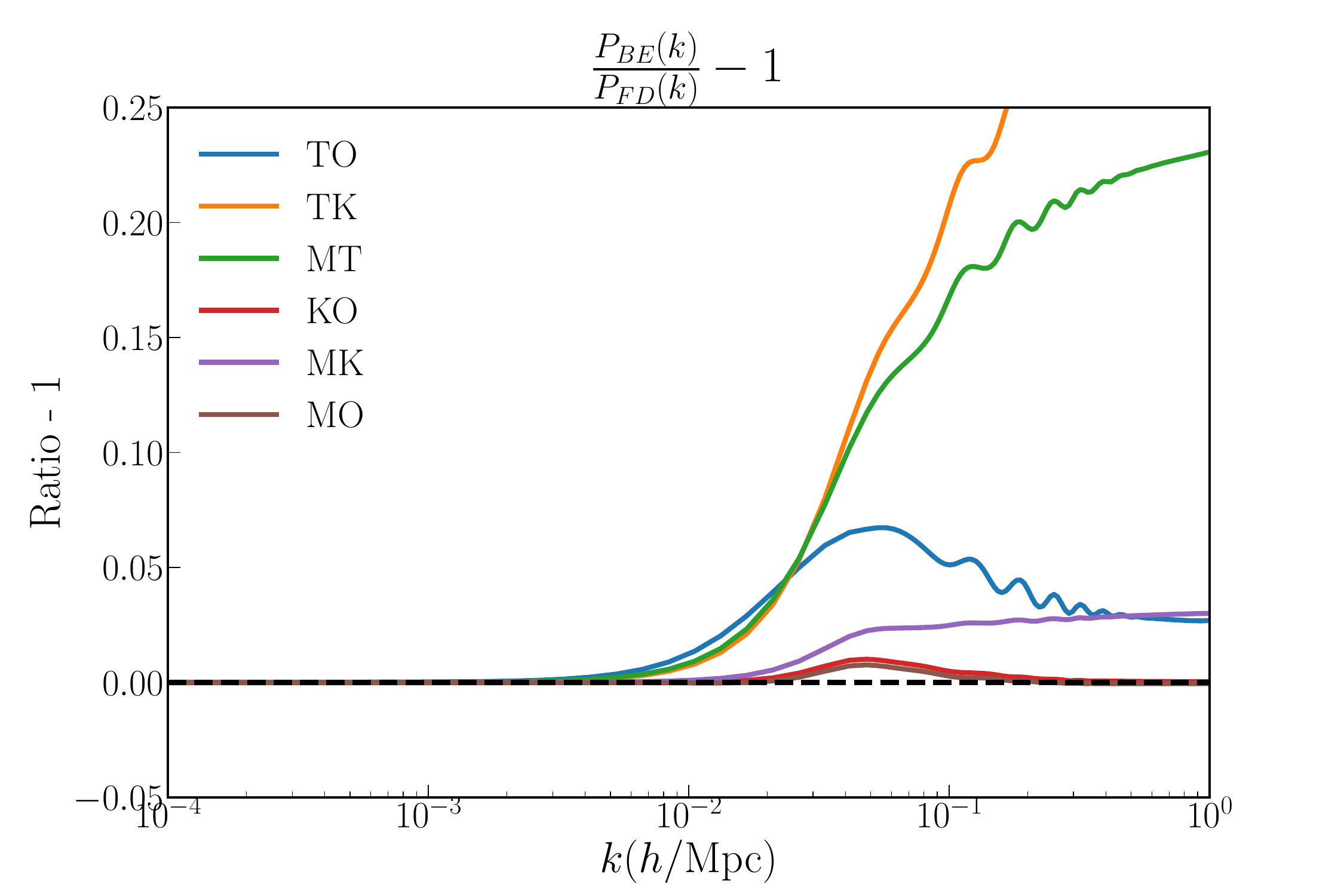}  
  \caption{Residual, defined as the ratio minus unity, of the total matter power spectra for the BE and FD LiMR cases. The figure shows the residuals of the linear matter power spectra computed using \texttt{CLASS} for the different cases described in the text.}
  \label{fig:pk_all}
\end{figure}

\section{Appendix}
\label{sec:app}

\begin{figure*}  
  \centering
  \includegraphics[width=\linewidth]{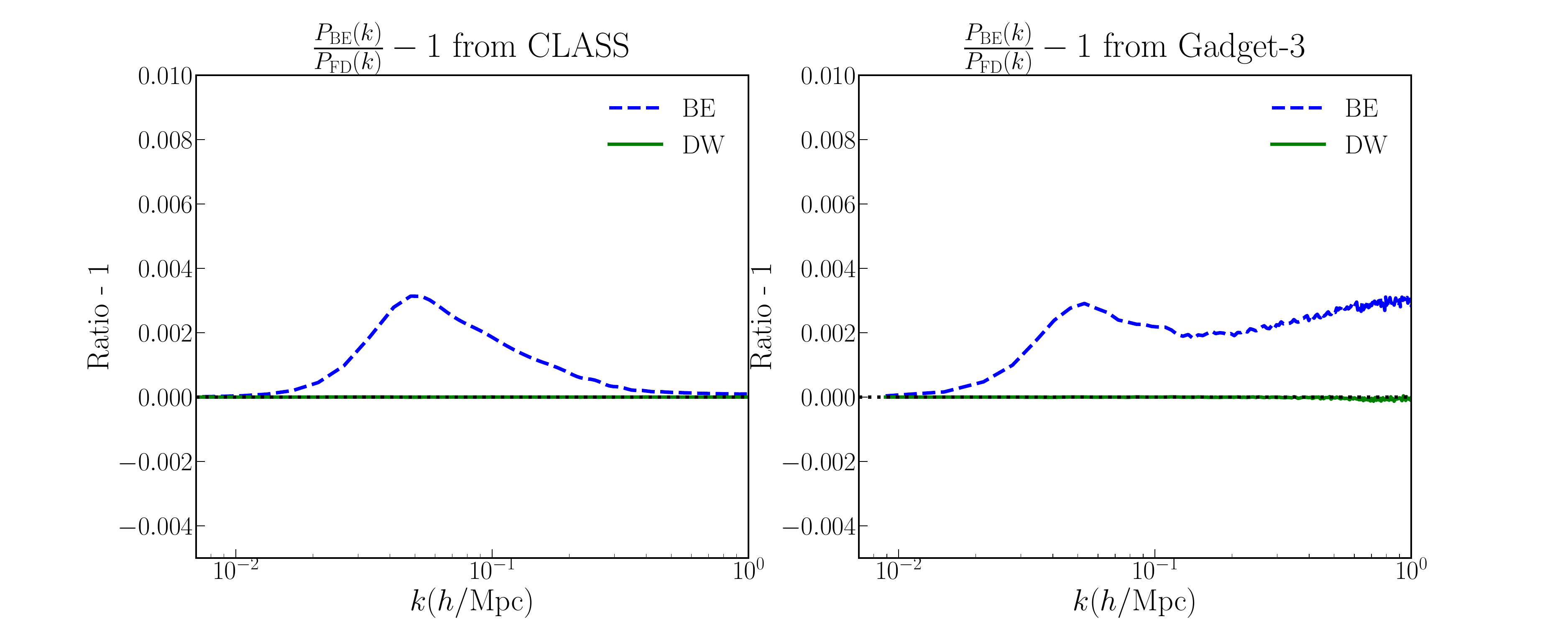}  
  \caption{This plot refers to the analysis done in section\,\ref{sec:5}. \textbf{Left panel:} Residuals of the total matter power spectra for the BE (blue dashed) and DW (green solid) cases relative to the FD case, computed using \texttt{CLASS}. \textbf{Right panel:} Corresponding residuals computed from the \texttt{Gadget-3} N-body simulations at redshift $z=0$. The figure compares the residuals obtained from linear theory (using \texttt{CLASS}) with those measured from the nonlinear matter power spectra in the N-body simulations (using \texttt{Gadget-3}).}
  \label{fig:class_0_2}
\end{figure*}

\begin{figure*}  
  \centering
  \includegraphics[width=\linewidth]{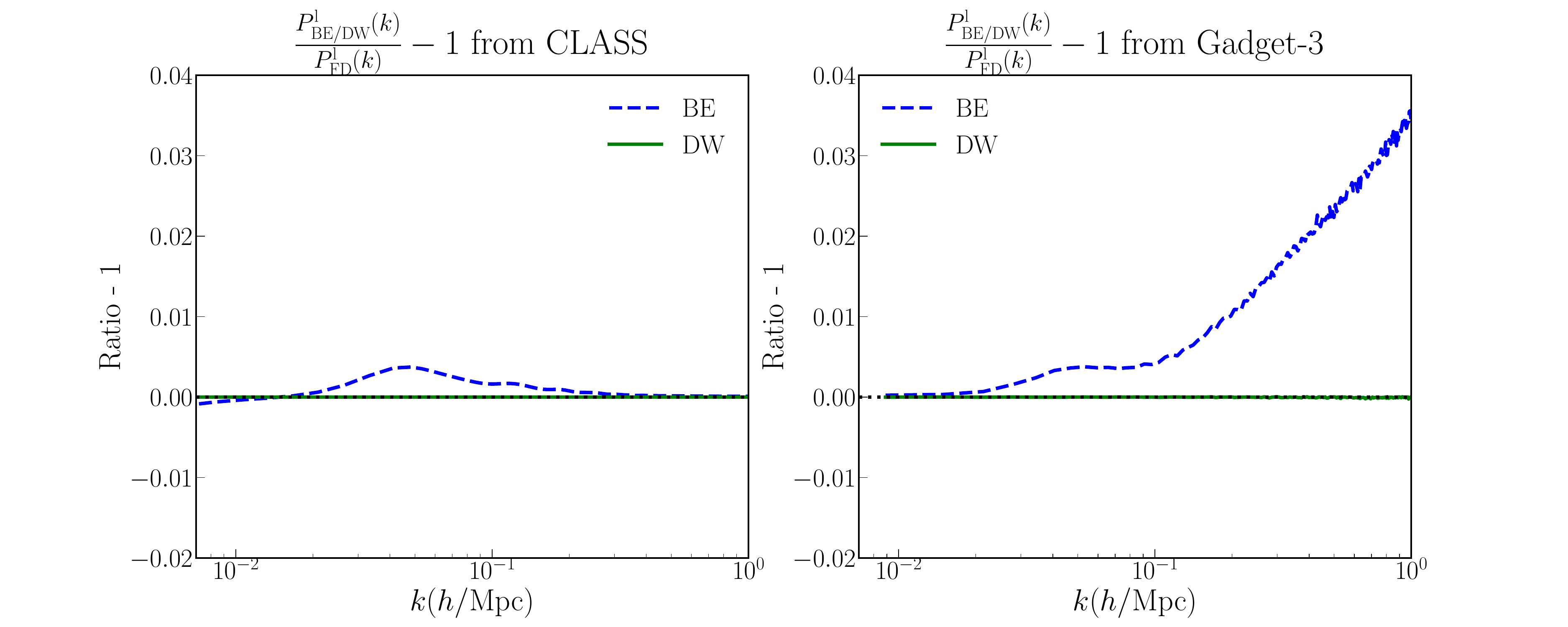}  
  \caption{This plot refers to the analysis done in section\,\ref{sec:5}. \textbf{Left panel:} Residuals of the only LiMR power spectra for the BE (blue dashed) and DW (green solid) cases relative to the FD case, computed using \texttt{CLASS}. \textbf{Right panel:} Corresponding residuals computed from the \texttt{Gadget-3} N-body simulations at redshift $z=0$. The figure compares the residuals obtained from linear theory (using \texttt{CLASS}) with those measured from the nonlinear matter power spectra in the N-body simulations (using \texttt{Gadget-3}).}
  \label{fig:class_0_l_2}
\end{figure*}

We seek to construct pairs of LiMR cosmologies with closely matched linear total matter power spectra, while allowing the underlying LiMR distribution functions to differ. In particular, we compare a model containing a fermionic LiMR with a FD distribution to one containing a bosonic LiMR with a BE distribution. The LiMR properties relevant for the linear and nonlinear evolution can be characterized by four quantities: the particle mass, $m_i$, the temperature, $T_i$, the free-streaming wavenumber, $k_{fs}$, and the LiMR matter density parameter, $\Omega_{\rm LiMR}$. However, $k_{fs}$ and $\Omega_{\rm LiMR}$ are determined by $m_i$ and $T_i$ through the relations given in Eqs.~\ref{eq:omega_fd}--\ref{eq:k_dw}. Consequently, only two of these quantities are independent. We therefore consider different matching prescriptions in which two quantities are held fixed between the FD and BE models, while the remaining two are determined by solving the corresponding equations. There are six possible choices for the pair of quantities that are held fixed:
\begin{enumerate}[label=]
\item TO: fixed $T_i$ and $\Omega_{\rm LiMR}$,
\item TK: fixed $T_i$ and $k_{\rm fs}$,
\item MT: fixed $m_i$ and $T_i$,
\item KO: fixed $k_{\rm fs}$ and $\Omega_{\rm LiMR}$,
\item MK: fixed $m_i$ and $k_{\rm fs}$,
\item MO: fixed $m_i$ and $\Omega_{\rm LiMR}$.
\end{enumerate}
For each of these prescriptions, we calculate the ratio of the linear total matter power spectra of the FD and BE models, as shown in Fig.~\ref{fig:pk_all}. Among the different prescriptions, the KO case, in which $k_{fs}$ and $\Omega_{\rm LiMR}$ are matched, provides the closest agreement between the two power spectra. The MO case, in which the LiMR mass and density parameter are matched, also produces a relatively close match. However, the power-spectrum ratio in the MO case exhibits a noticeable redshift dependence, whereas the ratio remains substantially more stable with redshift for the KO prescription. We therefore adopt the KO prescription for our analysis.

\newpage

\bibliographystyle{apsrev4-2}

\bibliography{main}





\end{document}